\documentclass[twocolumn]{aastex631}

\usepackage{amsmath}
\usepackage{xcolor}
\usepackage{tikz} 
\usetikzlibrary{shapes.geometric, arrows.meta, positioning}
\usepackage[hyphens]{url}

\shorttitle{Technosignature Search in Galaxy Clusters with MeerKAT}
\shortauthors{Uno et al.}

\begin{document}

\title{The First Large-scale Search for Technosignatures in Galaxy Clusters with MeerKAT}

\author[0000-0003-2792-4978]{Yuri Uno}
\affiliation{Department of Physics, National Cheng Kung University, No.1, University Road, Tainan City 70101, Taiwan}
\affiliation{Department of Physics, National Chung Hsing University, 145, Xingda Road, Taichung, 40227, Taiwan}

\author[0000-0002-8071-6011]{Daniel Czech}
\affiliation{Breakthrough Listen, University of Oxford, Department of Physics, Denys Wilkinson Building, Keble Road, Oxford, OX1 3RH, UK}

\author[0000-0002-4409-3515]{Chenoa D. Tremblay}
\affiliation{SETI Institute, 339 Bernardo Ave, Suite 200, Mountain View, CA 94043, USA}
\affiliation{Berkeley SETI Research Center, University of California, Berkeley, CA 94720, USA}
\affiliation{Department of Physics and Astronomy, University of New Mexico, Albuquerque, NM 87131, USA}
\affiliation{National Radio Astronomy Observatory, 1003 Lopezville Rd., Socorro, NM 87801, USA}

\author[0000-0001-7228-1428]{Tetsuya Hashimoto}
\affiliation{Department of Physics, National Chung Hsing University, 145, Xingda Road, Taichung, 40227, Taiwan}


\author[0000-0002-9875-7436]{James O. Chibueze}
\affiliation{UNISA Centre for Astrophysics and Space Sciences (UCASS),
College of Science, Engineering and Technology, University of South Africa, Cnr Christian de Wet Rd and Pioneer Avenue, Florida Park, 1709, Roodepoort, South Africa}
\affiliation{Centre for Space Research, North-West University, Potchefstroom Campus, Private Bag X6001, Potchefstroom, South Africa, 2520}
\affiliation{Department of Physics and Astronomy, Faculty of Physical Sciences, University of Nigeria, Carver Building, 1 University Road, Nsukka 410001, Nigeria}

\author[0000-0002-5819-6566]{I-Non Chiu}
\affiliation{Department of Physics, National Cheng Kung University, No.1, University Road, Tainan City 70101, Taiwan}

\author[0000-0002-6821-8669]{Tomotsugu Goto}
\affiliation{Department of Physics, National Tsing Hua University, 101, Section 2, Kuang-Fu Road, Hsinchu, 30013, Taiwan}
\affiliation{Institute of Astronomy, National Tsing Hua University, 101, Section 2, Kuang-Fu Road, Hsinchu, 30013, Taiwan}

\author[0009-0009-2940-0861]{Terry Long Phan}
\affiliation{Institute of Astronomy, National Tsing Hua University, 101, Section 2, Kuang-Fu Road, Hsinchu, 30013, Taiwan}



\begin{abstract}
The Search for Extraterrestrial Intelligence (SETI) has historically targeted individual stars within the Milky Way. The lack of confirmed technosignatures suggests the need to drastically expand this search volume. 
In the first and largest SETI survey of galaxy clusters ever attempted, we probed for large-scale supercivilizations, increasing the number of surveyed stars to $\sim2\times10^{12}$ and including the intracluster stellar population, which is not bound to any individual member galaxy. 
This unprecedented scale was made possible thanks to the newly implemented commensal observing capabilities of the MeerKAT telescope. Utilizing this system, we serendipitously observed 18 galaxy clusters between July and December 2023 in the UHF- and L-bands.
Data were processed with the BLUSE backend to search for narrowband signals ($\sim1\,\mathrm{Hz}$ resolution, $\pm10\,\mathrm{Hz~s^{-1}}$ drift rate, $290\,\mathrm{s}$ integration). 
No candidate signals were detected with $10<$ S/N $< 40$ and $|\dot{\nu}| > 0.2\,\mathrm{Hz~s^{-1}}$; this non-detection places one of the most stringent constraints to date on extragalactic technosignatures.
We conclude that fewer than about two in a trillion stars in these clusters host a detectable, continuous emitter directed toward Earth with an Effective Isotropic Radiated Power (EIRP) $\gtrsim 5\times10^{28}\,\mathrm{W}$ (corresponding to our sensitivity limit at the highest redshift in the sample).
An upper S/N cut used for RFI rejection further limits our sensitivity to transmitters above an EIRP threshold that varies across the sample, from $\sim3\times10^{28}$ to $\sim2\times10^{29}\,\mathrm{W}$ depending on target redshift and band.
\end{abstract}

\keywords{ \href{https://vocabs.ardc.edu.au/repository/api/lda/aas/the-unified-astronomy-thesaurus/5-0-0/resource?uri=http://astrothesaurus.org/uat/2128}{Technosignatures (2128)} --- \href{http://astrothesaurus.org/uat/2127}{Search for extraterrestrial intelligence (2127)} --- 
\href{http://astrothesaurus.org/uat/1338}{Radio astronomy (1338)} --- \href{http://astrothesaurus.org/uat/584}{Galaxy clusters (584)} --- \href{http://astrothesaurus.org/uat/508}{Extragalactic radio sources (508)} --- \href{http://astrothesaurus.org/uat/74}{Astrobiology (74)}}


\section{Introduction}
\label{sec:int}
The Search for Extraterrestrial Intelligence (SETI) is a field focused on exploring the possibility of intelligent or technologically capable life, offering one of the many approaches to addressing the origins of life \citep{2001ARA&A..39..511T, 2022ApJ...927L..30W}.  
As noted by Philip Morrison \citep{2024PhT....77b..36C}, what makes SETI unique is its potential not only to reveal the existence of extraterrestrial civilizations but also to provide insights into humanity's future (e.g., \citealt{2024arXiv240900067H}).
The most well-known framework for exploring such a future is the Kardashev scale, which measures a civilization's level of advancement based on energy consumption. The Kardashev equation, as redefined by \citet{2014ApJ...792...27W, 2020AJ....159..228G}, is: 
\begin{equation}
    K = \frac{\log(P)}{10},
\end{equation}
where $P$~(MW) is the power consumed by a civilization.

\begin{figure}
    \centering
    \includegraphics[width=1\linewidth]{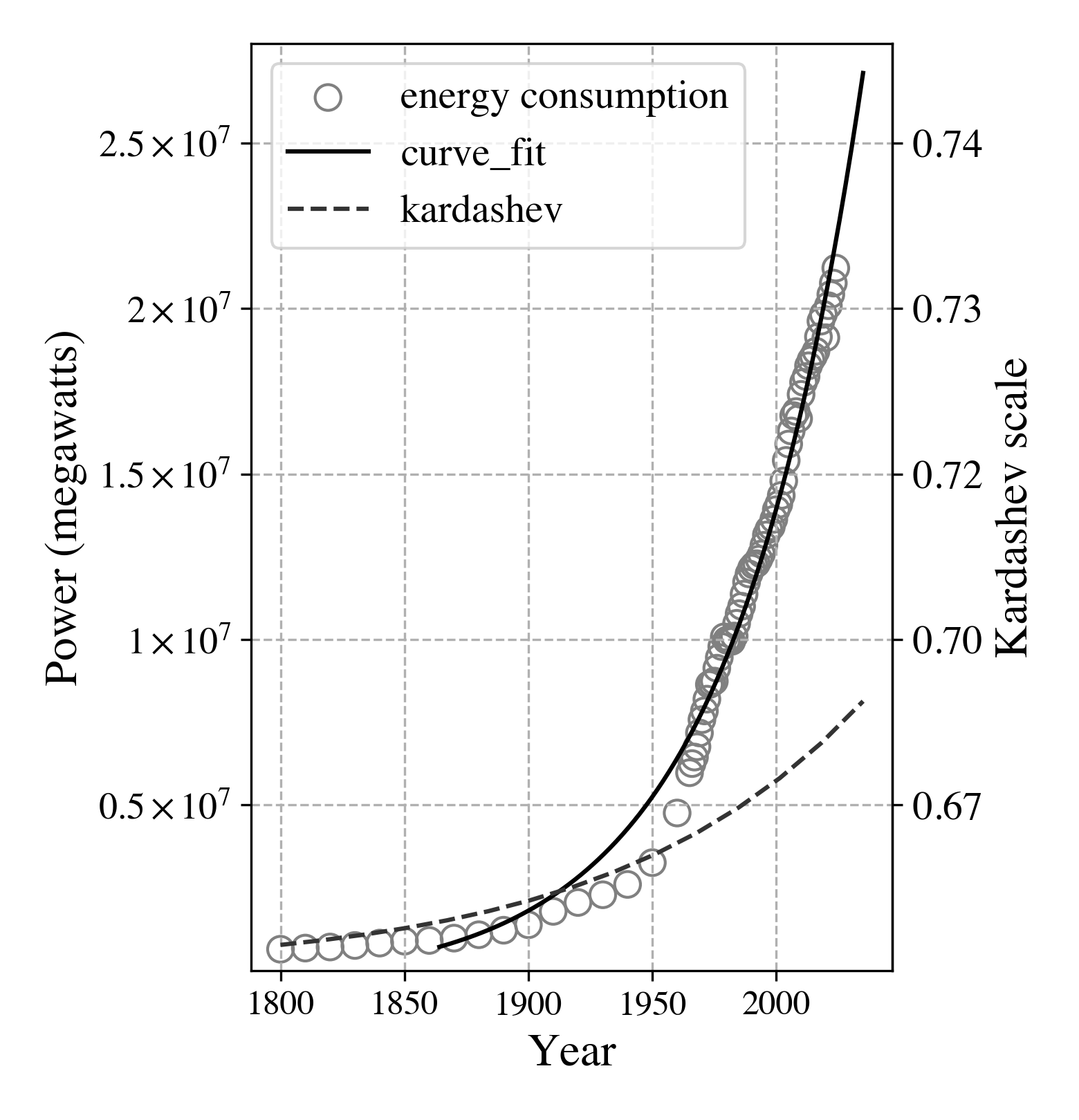}
    \caption{
    Global energy consumption and the Kardashev scale. Historical data \citep{owid-energy-production-consumption} are well described by an exponential model (solid line). Extrapolating this trend suggests that human civilization would reach Type I ($K=1$) 
     in a few centuries, Type~II ($K=2$) in $\sim$1500~years, and Type~III ($K=3$) in $\sim$2800~years.
    The dashed line shows the 1\% annual growth rate proposed by \citet{1964SvA.....8..217K}.
    }
    \label{fig:kardashev}
\end{figure}

Global energy consumption was recorded as 
$2.0\times10^{7}$~MW in 2025 
\citep{owid-energy-production-consumption}, placing Earth at $K_{\rm Earth}=0.73$ on the Kardashev scale. Assuming a constant exponential growth in energy consumption at 2\% per year, our civilization would reach Type~II ($K=2$) in $\sim$1500 years---less than half the length of recorded human history, 
which spans about 5,000 years \citep{woods2010visible}. This estimate is approximately 1,500 years earlier than Kardashev's original projection based on an annual growth rate of 1\% in 1964 (\citealt{1964SvA.....8..217K}, and also see Fig.~\ref{fig:kardashev}). 
Such a rapid transition toward a more energetic and detectable technosphere, however, remains subject to complex factors including a civilization's operational longevity and fundamental thermodynamic limits (e.g., \citealt{1978Sci...199..377S, 2025AcAau.229..831H, 2025AJ....169..118S}).

As Kardashev noted, if a Type~II or Type~III ($K=$~2 or 3, respectively) civilization exists anywhere in the Universe, its radio signals could be detectable by Earth-based radio telescopes \citep{1964SvA.....8..217K,2025AJ....169..118S}. However, since the beginning of radio SETI in 1959 by Frank Drake \citep{1961PhT....14d..40D}, the primary focus has been on searching for technosignatures within the Milky Way, typically targeting one stellar system at a time \citep[e.g.,][]{2004IAUS..213..423S, 2013ApJ...767...94S, 2016ApJ...825..155H, 2017ApJ...849..104E, 2018AJ....155..209M, 2019AJ....157..122P, 2020AJ....160...29S, 2020AJ....159...86P,2021AJ....161...55M, 2021AJ....161..286T, 2022AJ....163..104F, 2022AJ....164..160T, 2023AJ....165..132L, 2023AJ....165..255S, 2023MNRAS.522.3784W, 2023AAS...24144001T}. Although more than a hundred radio SETI projects have been conducted, no confirmed detections have yet been reported \citep{2001ARA&A..39..511T, 2024AcAau.225....1W}. 

These non-detections have motivated the search for technosignatures in rarely explored parameter space, including extragalactic targets. Although \citet{1964SvA.....8..217K} mentioned the possibility of detecting extragalactic civilizations, 
systematic studies of extragalactic SETI have only emerged recently. Before 2020, fewer than ten such searches had been carried out (e.g., \citealt{1971SvA....15..508T, 1980Icar...41..198C, 1996AJ....112..164S}).

In the post-millennial era, theoretical discussions began slightly earlier \citep{2015ApJ...810...23Z, 2018ApJ...862L..21N, 2021IJAsB..20..359L}, and observational searches soon followed. A key motivation behind these efforts lies in the unique observational advantages offered by extragalactic SETI. The ability to survey regions containing billions of stars simultaneously makes it a powerful approach. Recent studies targeting galaxies have demonstrated the efficiency of observing a vast number of stars at once \citep{2017AJ....153..110G, 2024AJ....167...10C}. Similarly, the re-analysis of archival SETI survey data to identify background extragalactic sources within the telescope beam has established some of the most stringent upper limits to date on the prevalence of powerful radio transmitters \citep{2023MNRAS.519.4581G, 2023MNRAS.522.4649U, 2024ApJ...972...76T}. These studies demonstrate the complementary role of exploring parameter spaces overlooked by previous SETI methods.

Building on SETI efforts that target individual stellar systems or galaxies---which typically host between $10^4$ and $10^{11}$ stars \citep{2024AJ....167...10C}---galaxy clusters represent a promising next step. These massive structures contain hundreds to thousands of galaxies, corresponding to a total stellar population ranging from $10^{10}$ to $10^{13}$ stars \citep{2015eaci.book.....S}. 
This immense aggregation of potential habitats makes clusters exceptionally target-rich environments for technosignature searches. Moreover, galaxy clusters offer diverse astrophysical conditions, encompassing both evolved elliptical galaxies and active star-forming spirals, thereby probing a broader range of possible civilization types and evolutionary stages. 
Such environments are theoretically favored for the large-scale expansion of technospheres due to their high galactic traversability \citep{2021IJAsB..20..359L}, where high stellar densities may facilitate more efficient large-scale expansion.

By surveying the full volume of a cluster, these observations efficiently probe a vast number of potential habitats within a single pointing. Their large angular extent and well-characterized positions further make them well suited for both targeted and commensal observations with modern radio telescope arrays. As such, SETI observations toward galaxy clusters provide an efficient strategy to survey an enormous number of stars simultaneously while complementing traditional Galactic or single-galaxy approaches.

In this paper, we report the results of our technosignature search towards 18 incidentally observed galaxy clusters (with redshifts 0.75--1.6), using commensal observations with the Breakthrough Listen backend system on the MeerKAT array.
Throughout this paper, we adopt a flat $\Lambda\text{CDM}$ cosmology with $H_0 = 70~\text{km}~\text{s}^{-1}~\text{Mpc}^{-1}$ ($h = 0.7$), $\Omega_{\rm m} = 0.3$, and $\Omega_{\Lambda} = 0.7$, consistent with the cosmology assumed in deriving the cluster masses $M_{500}$ from \citet{2022MNRAS.513.3946W}.

\section{Observations}
\label{sec:obs}
\subsection{The MeerKAT Array: Breakthrough Listen User Supplied Equipment (BLUSE)} 
The MeerKAT array, located in the Karoo region of the Northern Cape, South Africa, consists of 64 antennas, each 13.5~meters in diameter. The instrument is equipped with three primary receivers: UHF-band (544 to 1088\,MHz), L-band (856 to 1712\,MHz), and S-band (1750 to 3500\,MHz). As a precursor to the Square Kilometre Array (SKA), MeerKAT is designed for eventual integration into the SKA-Mid Array, a transition that will provide unprecedented sensitivity for future SETI observations~\citep{2015aska.confE.116S, 2016mks..confE...1J, 2026arXiv260627565T}. 

The Breakthrough Listen User Supplied Equipment \citep[BLUSE;][]{2021PASP..133f4502C,Czech_2026} 
is integrated into the MeerKAT backend as a part of the Breakthrough Listen project \citep{2017AcAau.139...98W}. 
BLUSE is specifically designed to perform autonomous, near-real-time searches for narrowband drifting signals that may indicate a technological origin. The system operates exclusively in a commensal mode, enabling high-cadence SETI surveys to be conducted simultaneously with other primary science programs without requiring dedicated telescope time.

BLUSE is designed to produce two distinct types of digitally processed data---coherent and incoherent---similar to the Commensal Open-source Multi-mode Interferometric Cluster (COSMIC) system on the Karl G. Jansky Very Large Array (VLA; \citealt{2024AJ....167...35T}). 

In coherent mode, the MeerKAT array operates as 
a phased array, where voltage signals from multiple MeerKAT antennas are phase-aligned and coherently summed. 
This beamforming process generates highly sensitive pencil beams with arcsecond-level spatial resolution. 
This configuration enables BLUSE to computationally track up to 64 targets simultaneously, producing high-time-resolution data streams for each source within the primary field of view of the individual antennas.

Conversely, in incoherent mode, the system records per-antenna power rather than phase-preserving voltages. The incoherent beam is formed by summing the power of all antennas without phase alignment, resulting in a sensitivity improvement proportional to $\sqrt{N}$ while maintaining the wide primary beam of a single antenna ($\sim1^\circ$). This mode sacrifices the fine spatial resolution of the coherent beams in exchange for a significantly larger field of view and reduced computational overhead.

These two modes complement each other effectively for SETI by providing distinct responses to astronomical signals and terrestrial interference. A genuine celestial signal maintains phase coherence throughout the array, producing a robust response in the coherent beam where the signal-to-noise ratio (S/N) increases proportionally to the number of antennas, $N$. In contrast, radio frequency interference (RFI) typically lacks this spatial coherence; it remains uncorrelated across the array and thus appears weak or unchanged when beamformed. Consequently, a direct comparison between the  incoherent sum and the coherent beam provides a definitive diagnostic of on-sky origin, serving as an intrinsic and powerful method for RFI mitigation. A comprehensive technical description of this implementation is provided in \citet{Czech_2026}.

\begin{figure}
    \centering
    \includegraphics[width=0.9\linewidth]{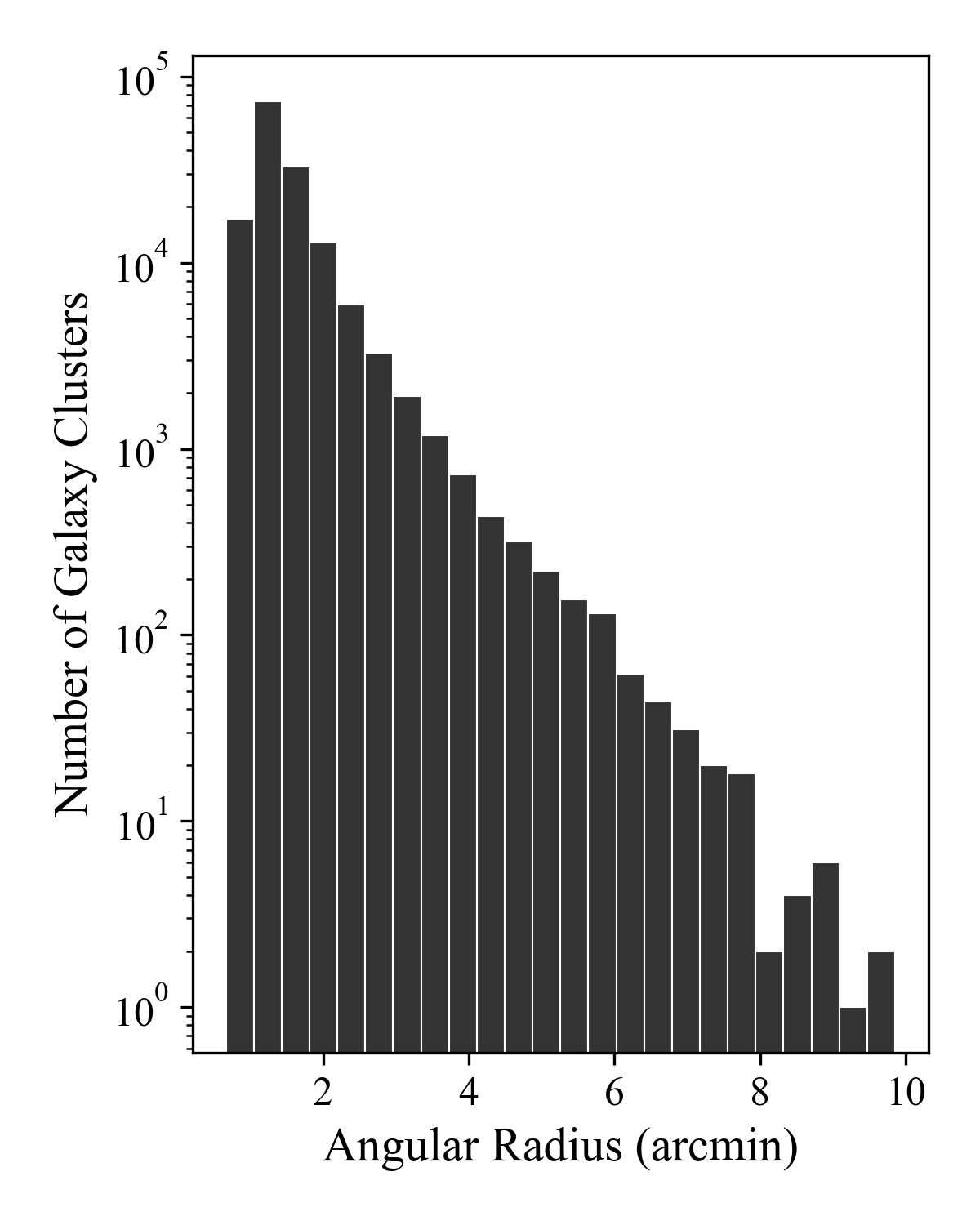}
    \caption{Distribution of angular radii for the galaxy cluster sample from \citet{2022MNRAS.513.3946W}, converted from physical $r_{500}$ radii using the angular diameter distance $D_A(z_{\mathrm{cl}})$. The median angular radius is $1.3\,\mathrm{arcmin}$.}
    \label{fig:apparent_size}
\end{figure}

\subsection{Galaxy Cluster Targets}
\label{sub:target}
 Since BLUSE operates commensally
 and does not conduct any dedicated observations of its own
 , our observable targets are limited to sources that incidentally fall within the  MeerKAT primary beam during observations conducted for other primary science objectives. 
 To maximize the probability of capturing high-value targets, we expanded the original BLUSE target list \citep{2021PASP..133f4502C} by integrating the comprehensive catalog of \citet{2022MNRAS.513.3946W}.
 This catalog contains 151,244 clusters in the southern sky, spanning a redshift range of $0.1 < z \lesssim 1.6$.
 These clusters were identified using data from the Dark Energy Survey (DES; \citealt{2016MNRAS.460.1270D}) and the Wide-field Infrared Survey Explorer (WISE; \citealt{2010AJ....140.1868W}). For each cluster, the catalog provides essential physical parameters, including the photometric redshift and $r_{500}$---defined as the radius within which the mean matter density is 500 times the critical density of the Universe \citep{2022MNRAS.513.3946W}.
Integrating this catalog enables the BLUSE system to autonomously identify when promising extragalactic SETI targets are present within the active field of view. 
When multiple catalog clusters fall within a single primary beam, coherent beams are allocated to a subset of these clusters following their order in the source catalog list (sorted by right ascension), rather than by an astrophysical prioritization criterion. 


\subsection{Tiling Coordinates}
The typical angular size of the galaxy clusters exceeds one arcminute, which is significantly larger than the MeerKAT synthesized beam generated by the array's coherent (beamforming) mode (see Fig.~\ref{fig:apparent_size}). We therefore arranged our pointings using a concentric circular tiling pattern to ensure extended coverage across each cluster. The total number of tiles $n$ is given by
\begin{equation}
 n=3m(m-1)+ 1 \quad(m \in \mathbb{N}),
\end{equation}
where $m$ represents the number of concentric rings (including the central beam) required to cover the angular diameter of the galaxy cluster, rounded up to the nearest integer. The FWHM of the synthesized beam is approximately
\begin{equation}
\label{eq:syn}
    \theta_{\mathrm{syn}} \simeq \frac{\lambda}{B_{\max}},
\end{equation}
where $\lambda$ is the observing wavelength and $B_{\max}$ is the maximum baseline distance. In our coordinate calculations, we fix the values of $\lambda$ and $B_{\max}$ at $36.7$~cm (the wavelength corresponding to the center frequency of the UHF-band) and $8$~km (the length of the longest MeerKAT baseline), respectively. 

 \begin{figure}[htbp]
    \centering
    \includegraphics[width=1\linewidth]{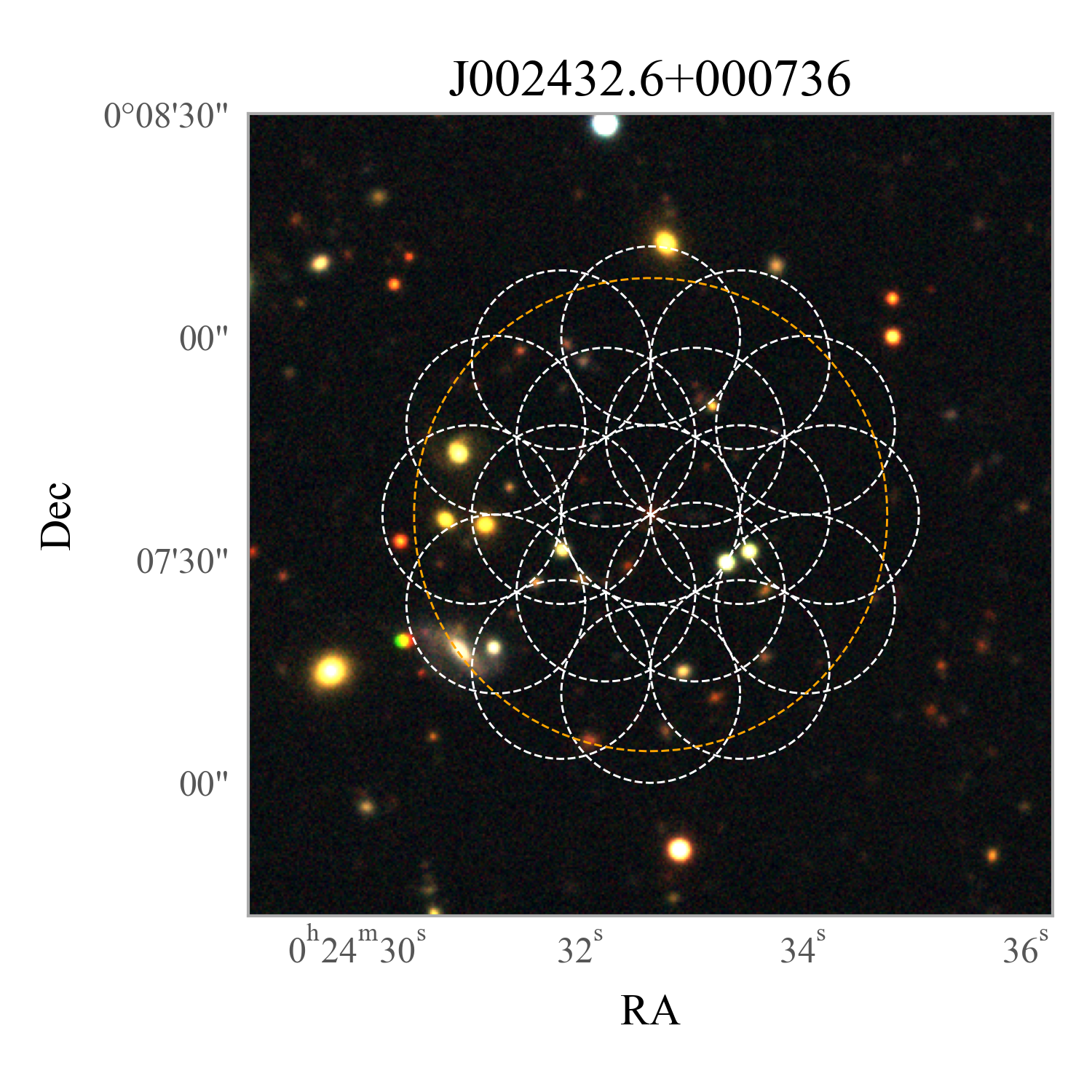}
    \caption{Tiling pattern for the galaxy cluster J002432.6+000736 at $z=0.916$. The yellow dashed circle indicates the apparent cluster size, defined by the $r_{500}$ radius (subtending $\sim 1\arcmin$), within which 10 galaxy candidates are identified. The white dashed circles represent the MeerKAT synthesized beams in the UHF band. Note that a 2~km maximum baseline is assumed here solely for visualization purposes to clearly illustrate the tiling geometry; the actual MeerKAT maximum baseline is 8~km. The background optical image is from DES, retrieved via the Astro Data Lab \citep{2014SPIE.9149E..1TF}.}
    \label{fig:tiling}
\end{figure}

The beam coordinates are positioned systematically in concentric rings around the cluster center. The position of each beam is computed based on its radial distance $r_i$ and its angular displacement $\theta_{i,j}$:
\begin{align}
x_{i,j} &= x + r_i \times \cos(\theta_{i,j}) \times \frac{1}{\cos(y_{i,j})} \label{eq:xj} \\
y_{i,j} &= y + r_i \times \sin(\theta_{i,j}),
\end{align}
where $(x, y)$ are the coordinates of the cluster center in right ascension and declination (J2000) in degrees. The term $1/\cos(y_{i,j})$ adjusts for the spherical geometry of the sky. The radial distance $r_i$ for the $i$-th concentric ring ($i = 0, 1, \dots, m-1$) is defined by:
\begin{equation}
\label{eq:radial}
    r_i = (2 r_{\mathrm{beam}} - r_{\mathrm{overlap}}) \times i,
\end{equation}
where $r_{\mathrm{beam}} = \theta_{\mathrm{syn}} / 2$. We set the overlap factor equal to the beam radius ($r_{\mathrm{overlap}} = r_{\mathrm{beam}}$), meaning each successive ring is placed outwards by exactly one beam radius. 

To maintain a uniform angular distribution, the number of beams increases by six for each successive ring. The angular position $\theta_{i,j}$ of the $j$-th beam within the $i$-th ring ($i \ge 1$) is:
\begin{equation}
\label{eq:angle}
\theta_{i,j} = \frac{j \pi}{3i},
\end{equation}
where the index $j$ ranges from $0$ to $6i-1$. This radial grid pattern provides extended coverage of the target region. 
We cap the tiling at $m = 5$ ($n = 61$
beams), the largest configuration within the 64-beam limit of the BLUSE beamformer. 
Furthermore, the central coordinate of each galaxy cluster was added to the commensal pipeline's target selector, ensuring that whenever a target fell within the primary observer's field of view, it was prioritized for beamforming (see Fig.~\ref{fig:tiling}).

 \begin{figure*}
    \centering
    \includegraphics[width=1\linewidth]{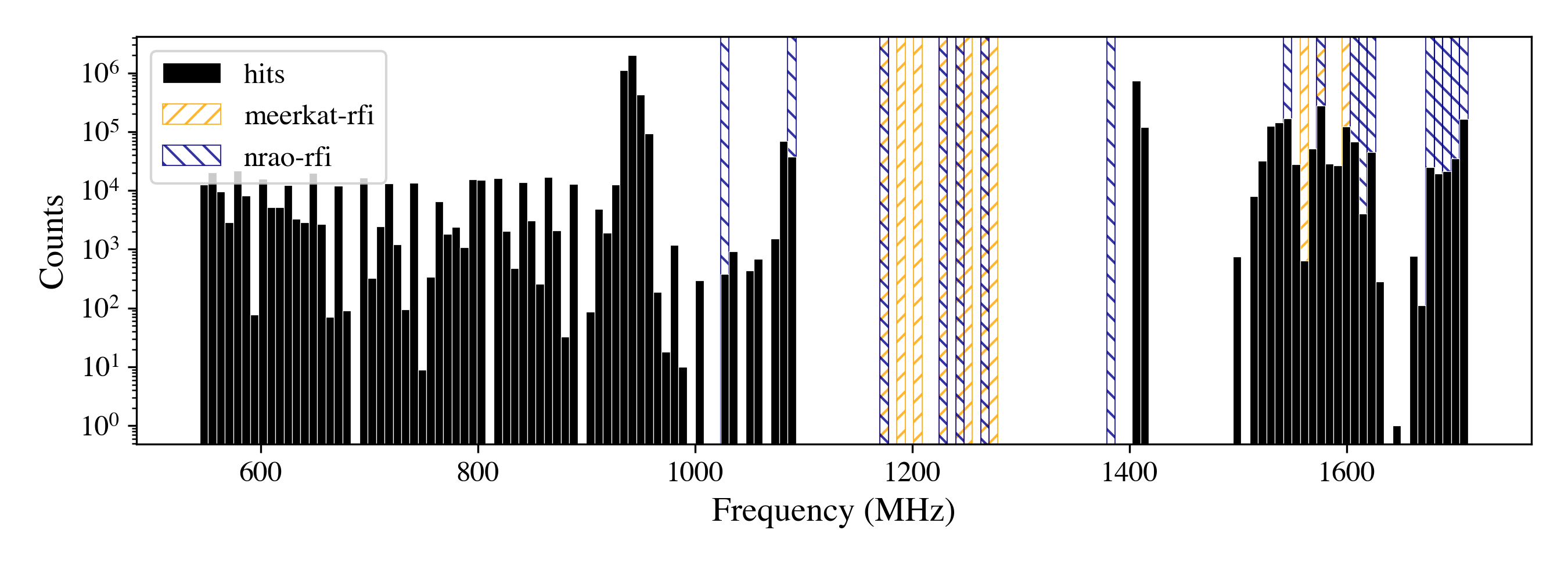}
    \caption{Histogram of all detected hit frequencies across the UHF and L-band coverage (black) before applying any RFI criteria. Hatched vertical intervals denote known RFI-contaminated frequencies: orange forward-slashed bars for MeerKAT RFI and blue back-slashed bars for NRAO RFI. To ensure consistency, the RFI highlights are mapped directly to the histogram's frequency bins; any bin containing a known RFI frequency is fully highlighted. The close alignment between the hit distribution and these intervals indicates that a substantial fraction of raw detections arises from persistent narrowband interference, rather than astronomical signals.}
    \label{fig:hits_histogram}
\end{figure*}
\noindent

In practice, the executed observations deviated from a true hexagonal lattice. Although the intention was to pack the beams optimally, the implemented algorithm (Eqs.~\ref{eq:radial} and~\ref{eq:angle}) generated a radial grid. Additionally, the $1/\cos(\mathrm{Dec})$ correction in Eq.~(\ref{eq:xj}) was inadvertently omitted from the real-time pointing coordinates. We note that $f_{\rm cov}$ and $f_{\rm NFW}$ (Tables~\ref{tab:galaxy_cluster_uhf} and~\ref{tab:galaxy_cluster_l}) were computed from the beam coordinates as actually executed, so they correctly reflect the observed footprint. Test calculations indicate that for the number of rings used in this work ($m \le 5$), this radial geometry introduces a worst-case sensitivity loss of $\sim 9\%$ relative to a true hexagonal lattice with identical nearest-neighbor spacing. Because our upper limits rely on the minimum sensitivity at the beam center ($\mathrm{EIRP}_{\min}$) rather than modelling continuous spatial sensitivity, these geometric discrepancies do not affect our scientific conclusions. Nevertheless, to maximize contiguous sky sensitivity, we strongly recommend that future commensal pipelines adopt a true hexagonal lattice.

\section{Analysis}
\subsection{\texttt{seticore}}
\label{sub:seticore}
\texttt{seticore}\footnote{\url{https://github.com/lacker/seticore}} is a software package that includes a GPU-accelerated C++ implementation of \texttt{turboSETI}. It also includes a Python-based viewer for visualizing the pipeline's output stamp files.
\texttt{seticore} searches for drifting narrowband ($\sim 1~\mathrm{Hz}$ wide channel) signals that may indicate an artificial origin using a Taylor tree search algorithm \citep{1974A&AS...15..367T, 2019ApJ...884...14S}. 
\texttt{seticore} has been deployed on MeerKAT as part of the pipeline running on the BLUSE system, where it processes the observed data in near real time. Any fine-frequency channel that exceeds a minimum S/N threshold is flagged as a ``hit'' \citep{2017ApJ...849..104E,2024AJ....167...35T} and saved to the data server.  In this work, we analyze the resulting \texttt{seticore} data products, which include all detected hits with an S/N greater than~6 and drift rates within $\pm 10~\mathrm{Hz\,s^{-1}}$.
Hits and observational metadata are stored in three file types: \emph{hits}, \emph{stamps}, and \emph{bfr5} files.

The \emph{hits} files contain detection metadata---such as the hit frequency, S/N, and drift rate---along with a small filterbank segment centered on the detection, typically spanning $\sim\pm200$\,Hz. The \emph{stamps} files contain upchannelised complex raw voltage data for each antenna, enabling the synthesis of arbitrary coherent and incoherent beams across the primary field of view for flexible post-detection analysis. Owing to storage constraints, stamps are recorded for only a subset of detections---specifically, up to the top three hits (ranked by S/N) within a given observation segment.

The \emph{bfr5} files serve as beamformer recipe files that provide a structured overview of the observing context, documenting telescope settings, beam pointing coordinates, geometric delays, and calibration gain solutions.

\subsection{RFI Mitigation Pipeline}
\label{sub:rfi-mitigation}

Using \texttt{seticore}, BLUSE recorded 6{,}336{,}025 hits from 18 incidentally observed galaxy clusters over $\sim 4.9$~hours of commensal observing (61 individual observations, each 290~s in duration), collected across 11 days between July and December 2023 in the UHF and L bands (no S-band data were analyzed). The frequency distribution of these initial detections is shown in Fig.~\ref{fig:hits_histogram}. The properties of these 18 galaxy clusters are summarized in Tables~\ref{tab:galaxy_cluster_uhf} and~\ref{tab:galaxy_cluster_l}. Depending on the receiver configuration selected by the primary observer, the resulting dynamic spectra possess fine spectral resolutions of 1.01~Hz or 1.59~Hz, with corresponding temporal resolutions of approximately 8~s or 5~s, respectively. In total, the recorded search products (hits and stamps) amounted to roughly 2.5~TB.

As is typical for commensal SETI surveys, the initial detections are heavily dominated by anthropogenic RFI, originating from signals such as instrumental spurious tones, television broadcasts, and radio emissions from airplanes and satellites (e.g., \citealt{2025PASA...42...10D, 2025A&A...699A.307G}). 
To filter out this terrestrial background and isolate signals of potential extragalactic origin, we apply the RFI mitigation techniques described below; an overview of the full pipeline is illustrated in Fig.~\ref{fig:flowchart}.

\begin{deluxetable*}{lcccccccccc}
\tablecaption{Galaxy Cluster Properties and Search Results (UHF Band) \label{tab:galaxy_cluster_uhf}}
\tablewidth{0pt}
\tablehead{
\colhead{Cluster} & \colhead{$z$} & \colhead{$M_{500}$} & \colhead{$N_{\rm gal}$} & \colhead{$N_{\rm beam}$} &
\colhead{$f_{\rm cov}$} & \colhead{$f_{\rm NFW}$} & \colhead{$N_{\star,\rm searched}$} & \colhead{$N_{\rm gal,searched}$} &
\colhead{EIRP$_{\min}$} & \colhead{EIRP$_{\max}$} \\
\colhead{} & \colhead{} & \colhead{($10^{14}\,M_\odot$)} & \colhead{} & \colhead{} & \colhead{} & \colhead{} & \colhead{($10^{11}$)} & \colhead{} & \colhead{(W)} & \colhead{(W)}
}
\startdata
J002415.7$-$261952 & 0.7544 & 0.79 & 12 & 1 & 0.00608 & 0.02801 & 0.26 & 0.31 & $1.00 \times 10^{28}$ & $4.02 \times 10^{28}$\\
J002429.2$+$001044 & 0.8319 & 1.24 & 12 & 19 & 0.04695 & 0.12470 & 1.69 & 1.37 & $1.28 \times 10^{28}$ & $5.11 \times 10^{28}$\\
J002431.6$+$000440 & 0.8835 & 0.76 & 8 & 39 & 0.08207 & 0.30737 & 3.86 & 3.15 & $1.48 \times 10^{28}$ & $5.93 \times 10^{28}$\\
J002432.6$+$000736 & 0.9160 & 0.82 & 10 & 4 & 0.01554 & 0.06775 & 0.67 & 0.61 & $1.62 \times 10^{28}$ & $6.48 \times 10^{28}$\\
J002444.5$-$252714 & 0.9386 & 0.85 & 9 & 1 & 0.00660 & 0.01993 & 0.20 & 0.16 & $1.72 \times 10^{28}$ & $6.88 \times 10^{28}$\\
J002446.3$-$260507 & 0.9196 & 0.91 & 16 & 14 & 0.04314 & 0.10709 & 1.15 & 1.61 & $1.64 \times 10^{28}$ & $6.54 \times 10^{28}$\\
J002520.6$+$000402 & 1.1165 & 1.67 & 14 & 1 & 0.00405 & 0.01457 & 0.25 & 0.19 & $2.64 \times 10^{28}$ & $1.06 \times 10^{29}$\\
J002522.1$-$262829 & 1.1445 & 0.92 & 8 & 2 & 0.01072 & 0.08121 & 1.92 & 1.57 & $2.81 \times 10^{28}$ & $1.12 \times 10^{29}$\\
J002535.2$-$263825 & 0.8613 & 1.19 & 17 & 48 & 0.08178 & 0.29624 & 3.89 & 4.74 & $1.39 \times 10^{28}$ & $5.57 \times 10^{28}$\\
J002611.8$-$264349 & 0.8428 & 1.09 & 16 & 40 & 0.06436 & 0.26730 & 4.71 & 5.01 & $1.32 \times 10^{28}$ & $5.28 \times 10^{28}$\\
\enddata
\tablecomments{
Column (1): Target galaxy cluster name.
Column (2): Redshift of the cluster taken from the parent catalog \citep{2022MNRAS.513.3946W}.
Column (3): Cluster mass $M_{500}$, taken from the parent catalog \citep{2022MNRAS.513.3946W}, used to derive the stellar mass via the \citet{2018MNRAS.478.3072C,2025A\string&A...704A.110C} scaling relations.
Column (4): Number of member galaxy candidates within $r_{500}$, $N_{\rm gal}$, taken from the parent catalog \citep{2022MNRAS.513.3946W}.
Column (5): Number of UHF-band synthesized beams falling within $r_{500}$, $N_{\rm beam}$.
Column (6): Fractional geometric area coverage of the cluster, $f_{\rm cov}$, computed numerically using a 2D mesh grid with a resolution of 0.01 arcmin, accounting for the overlap of the synthesized beams.
Column (7): NFW-weighted fractional coverage, $f_{\rm NFW}$, representing the effective
fraction of the cluster's mass covered by the observations (see Section~\ref{sub:stellarmass}).
Column (8): Number of stars effectively searched, $N_{\star,\rm searched} = M_{\star,\rm searched}/M_\odot$, assuming one star per solar mass; see Table~\ref{tab:stellarmass} for the mass decomposition.
Column (9): Number of member galaxies effectively searched,
$N_{\rm gal,searched} = (N_{\rm gal}-1)\,f_{\rm NFW} + I_{\rm BCG}$, where the BCG
is counted through the indicator $I_{\rm BCG}$ (Table~\ref{tab:stellarmass})
rather than by the NFW weighting.
Columns (10) and (11): EIRP$_{\min}$ and EIRP$_{\max}$ for the UHF band.
Given how low the maximum drift rate for which the full signal power is recovered
($\dot{\nu}_{\mathrm{max}} = \Delta\nu/\Delta T$, where $\Delta T$ is the accumulation
length) is for the observing configurations used here, even modest drift rates incur a sensitivity loss by a factor of a few, rising to several tens near the edges of our searched drift rate range (see Section~\ref{subsub:transmitter_rate}). The EIRP values in Columns (10) and (11) assume the ideal case $\eta_{\rm drift}=1$; because our drift rate cut ($|\dot{\nu}| > 0.2\,\mathrm{Hz\,s^{-1}}$) lies above $\dot{\nu}_{\mathrm{max}}$ in the UHF band, the effective UHF values are larger by at least a factor of $\sim1.6$. }
\end{deluxetable*}

\begin{deluxetable*}{lcccccccccc}
\tablecaption{Galaxy Cluster Properties and Search Results (L Band) \label{tab:galaxy_cluster_l}}
\tablewidth{0pt}
\tablehead{
\colhead{Cluster} & \colhead{$z$} & \colhead{$M_{500}$} & \colhead{$N_{\rm gal}$} & \colhead{$N_{\rm beam}$} &
\colhead{$f_{\rm cov}$} & \colhead{$f_{\rm NFW}$} & \colhead{$N_{\star,\rm searched}$} & \colhead{$N_{\rm gal,searched}$} &
\colhead{EIRP$_{\min}$} & \colhead{EIRP$_{\max}$} \\
\colhead{} & \colhead{} & \colhead{($10^{14}\,M_\odot$)} & \colhead{} & \colhead{} & \colhead{} & \colhead{} & \colhead{($10^{11}$)} & \colhead{} & \colhead{(W)} & \colhead{(W)}
}
\startdata
J002220.7$-$415101 & 1.4775 & 1.88 & 8 & 18 & 0.03459 & 0.18055 & 3.51 & 1.26 & $4.23 \times 10^{28}$ & $1.69 \times 10^{29}$\\
J002236.8$-$421734 & 1.4082 & 0.97 & 8 & 7 & 0.01528 & 0.10700 & 2.20 & 1.75 & $3.75 \times 10^{28}$ & $1.50 \times 10^{29}$\\
J002344.4$-$422555 & 1.1987 & 1.06 & 7 & 18 & 0.03037 & 0.16774 & 3.23 & 2.01 & $2.52 \times 10^{28}$ & $1.01 \times 10^{29}$\\
J002410.2$-$261138 & 0.9409 & 0.86 & 11 & 1 & 0.00262 & 0.01187 & 0.12 & 0.12 & $1.38 \times 10^{28}$ & $5.54 \times 10^{28}$\\
J002418.3$-$421305 & 1.6033 & 1.31 & 8 & 7 & 0.01300 & 0.09560 & 2.69 & 1.67 & $5.17 \times 10^{28}$ & $2.07 \times 10^{29}$\\
J002438.6$-$420215 & 0.8123 & 0.84 & 11 & 12 & 0.01608 & 0.10723 & 2.25 & 2.07 & $9.64 \times 10^{27}$ & $3.85 \times 10^{28}$\\
J002445.1$-$262639 & 0.7554 & 0.87 & 13 & 42 & 0.06832 & 0.22144 & 2.24 & 2.66 & $8.06 \times 10^{27}$ & $3.22 \times 10^{28}$\\
J002446.3$-$260507 & 0.9196 & 0.91 & 16 & 20 & 0.03270 & 0.13152 & 1.41 & 1.97 & $1.31 \times 10^{28}$ & $5.23 \times 10^{28}$\\
J002452.4$-$421441 & 1.5973 & 2.42 & 6 & 1 & 0.00208 & 0.01131 & 0.27 & 0.06 & $5.12 \times 10^{28}$ & $2.05 \times 10^{29}$\\
\enddata
\tablecomments{
Same as Table~\ref{tab:galaxy_cluster_uhf}, but for the L band.
J002446.3$-$260507 is the only cluster observed in both bands (cf.\ Table~\ref{tab:galaxy_cluster_uhf}); note that both $N_{\star,\rm searched}$ and EIRP values differ between bands due to the different coverage fraction and SEFD assumed for UHF and L.
}
\end{deluxetable*}

\subsubsection{Non-zero Drift Rate}

\label{subsub:drift_rate}
Our first step is to filter out terrestrial RFI by identifying signals with zero drift rates. 
Since RFI sources typically share the same reference frame as the telescope, they exhibit a drift rate at or very close to zero. 
In contrast, a genuine extraterrestrial signal will possess a non-zero frequency drift induced by the relative motion between the transmitter and the receiver. 
For example, Earth's orbital and rotational motion alone ($a_{\parallel}\lesssim0.04~\mathrm{m\,s^{-2}}$) imparts a Doppler drift of up to
$\sim0.15~\mathrm{Hz~s^{-1}}$ at 1.1~GHz \citep{2019ApJ...884...14S}, with the
transmitter's own motion potentially contributing further. 

In practice, stationary interferers are not recovered at exactly zero drift. The de-Doppler
search evaluates a discrete set of drift trials, and residual power from a stationary signal is
distributed over the trials adjacent to zero, so that strong local interference produces hits at
small but non-zero drift rates. We therefore require a rejection threshold wider than a single
drift rate trial, and adopt $|\dot{\nu}| > 0.2~\mathrm{Hz~s^{-1}}$, which we found empirically to
suppress this residual population. We note that this threshold is deliberately conservative: a transmitter with
Earth-like kinematics at $z \simeq 1$ contributes only
$\sim 0.05$--$0.07\,\mathrm{Hz\,s^{-1}}$ to the observed drift (Section~\ref{subsub:redshift_drift}), so our limits apply to signals observed with
$|\dot{\nu}| > 0.2\,\mathrm{Hz\,s^{-1}}$ rather than to the full transmitter population. 
A transmitter could also correct for its own drift, so that the signal has zero drift in the Solar System barycentric frame but still shows the drift from Earth's motion in our topocentric data; such signals would likewise be removed by this criterion. 
Recovering this regime --- for example by applying the array-based spatial tests of Section~\ref{sub:array_consistency}
{or machine-learning classification of 
low-drift candidates --- is a natural target for future work.

 \begin{figure}
    \centering
    \includegraphics[width=0.8\linewidth]{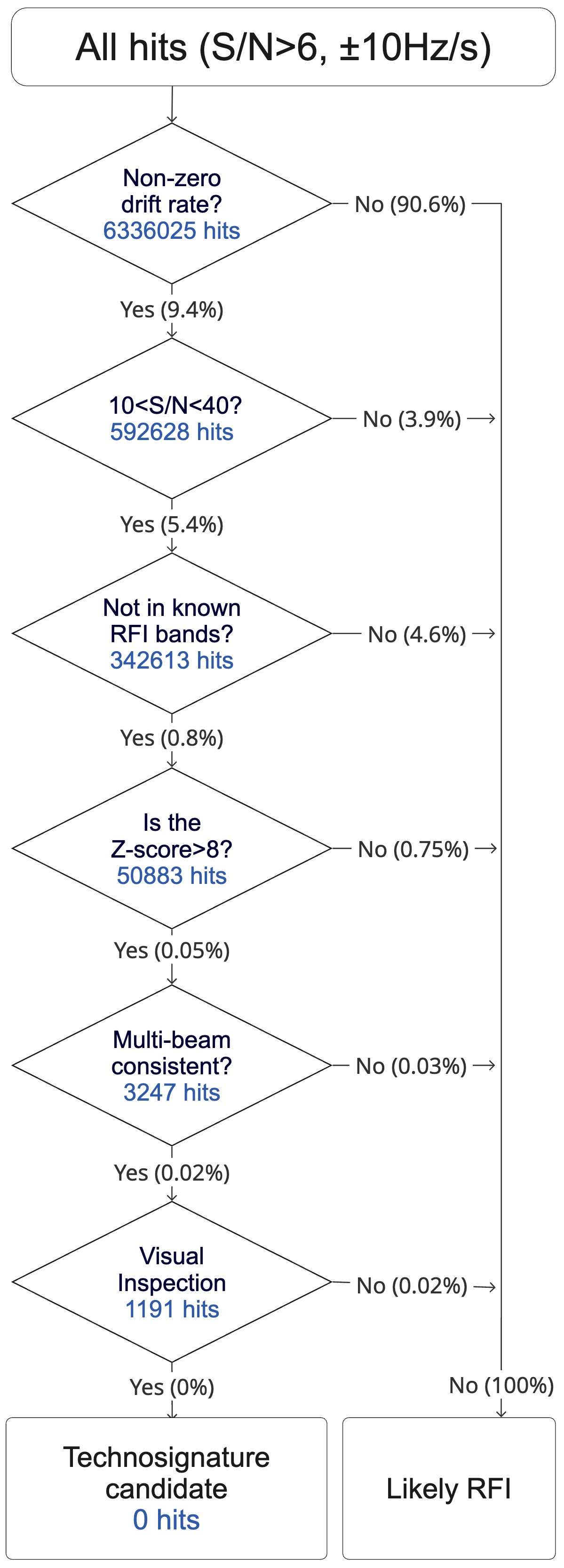}
    \caption{Flowchart of the RFI-mitigation pipeline applied in this work. Starting from all detected hits, successive filters remove zero-drift-rate events, hits outside $10 < \mathrm{S/N} < 40$, signals in known RFI bands, outliers in robust Z-score, and events inconsistent across multiple beams. The remaining hits undergo visual inspection. No technosignature candidates were identified.}
    \label{fig:flowchart}
\end{figure}

To robustly eliminate local interference---including sources with slight frequency instabilities---we discard signals near zero and classify those with drift rates outside 
$0 \pm 0.2~\mathrm{Hz~s^{-1}}$ as non-zero-drift candidates.

\subsubsection{S/N Limit}
\label{subsub:snr}
Next, we impose constraints on the S/N. Because the raw data still contain marginal hits below our adopted analysis threshold, we apply a strict lower cut-off of $\mathrm{S/N} > 10$. 

We estimate the sensitivity of our MeerKAT observations using the radiometer equation adopted for coherent beamforming \citep{2024PASA...41...37P, 2026AJ....171..210T}:
\begin{equation}
\label{eq:radiometer}
    F_{\min} = \frac{\mathrm{SEFD}}{\eta_{\mathrm{b}}N\sqrt{N_{\mathrm{pol}} \times t_{\mathrm{int}} \times \Delta \nu}}\,\frac{\mathrm{S/N}}{\eta_{\mathrm{drift}}}
\end{equation}
where $F_{\min}$ is the minimum detectable flux density, SEFD is the system equivalent flux density, $\eta_{\mathrm{b}}$ is the beamforming efficiency, $N$ is the number of antennas, $N_{\mathrm{pol}}$ is the number of polarizations, $t_{\mathrm{int}}$ is the integration time, and $\Delta \nu$ is the channel bandwidth. The factor $\eta_{\rm drift} \le 1$ accounts for the loss of signal power to Doppler smearing (Section~\ref{subsub:transmitter_rate}); the sensitivity quoted below assumes the ideal case $\eta_{\rm drift} = 1$. 

For our observations, we adopt $\mathrm{S/N}=10$, $\mathrm{SEFD}\sim400$\,Jy at L-band (and $\sim500$\,Jy at UHF), $\eta_{\mathrm b}=0.9$, $N=60$, $\Delta \nu=1$\,Hz, $t_{\mathrm{int}}=290$~s, and $N_{\mathrm{pol}}=2$. This yields a sensitivity limit of $\sim$3~Jy (L-band) and $\sim$4~Jy (UHF-band).

For the upper limit, we note that any extragalactic technosignature is expected to be extremely faint. 
For comparison, fast radio bursts (FRBs) are among the brightest known extragalactic radio transients; for example, FRB~20220610A, at $z \sim 1$ 
was detected with a fluence of $45$\,Jy\,ms \citep{2023Sci...382..294R}, corresponding to a peak flux density of $\sim8$\,Jy over its observed width.
Because natural astrophysical processes do not generate extremely bright, ultra-narrowband signals, any feature with an exceptionally high ${\rm S/N}$ (e.g.,\ ${\rm S/N} > 40$) would greatly exceed the expected flux density of any plausible 
extragalactic emission
at cosmological distances. 
Specifically, an S/N of 40 corresponds to an EIRP of order $10^{29}$\,W at $z=1$. Although such extreme Kardashev-scale power levels are of theoretical interest, in the context of our current pipeline, these high-S/N detections are statistically dominated by local RFI and instrumental artifacts. Therefore, to minimize false positives, we retain only hits with $10 < \mathrm{S/N} < 40$ for further analysis.
This upper S/N cut renders our survey insensitive to transmitters above an EIRP threshold that, like EIRP$_{\min}$, depends on each target's redshift and band. Across our sample this threshold ranges from $\sim3\times10^{28}$ W to $\sim2\times10^{29}$ W (per-target values in Tables~\ref{tab:galaxy_cluster_uhf} and~\ref{tab:galaxy_cluster_l}), so our constraints apply only within these bounded, target-dependent EIRP ranges.

\subsubsection{Known RFI Frequency}
RFI arises from a wide range of sources, including communication systems (e.g., cellular towers, Wi-Fi, TV broadcast), aircraft and satellite transmitters, local electronics near the receiver (e.g., power supplies, computers), and instrumental effects such as clock harmonics. 

The dominant RFI sources in the L band are documented in  \citet{2025MNRAS.536.1035E} and in the National Radio Astronomy Observatory (NRAO) RFI database.
\footnote{\url{https://science.nrao.edu/facilities/vla/observing/RFI/L-Band}}
Using these references and accounting for both transmitter types and the geographic location of the emitting system, we excluded known contaminated frequency intervals from our analysis. 
Fig.~\ref{fig:hits_histogram} illustrates the distribution of detected hit frequencies and highlights which features correspond to known terrestrial interference.   

\subsubsection{Robust Z-score}
We analyze the distribution of the remaining detected signal frequencies to identify the frequency channels that systematically produce detections at anomalously high rates across the data. 
As different observations cover different portions of the bandpass, we first divide the frequency range into fixed-width bins and compute, for each bin, the number of detected
signals normalized by the number of observations that contribute to that bin. This yields a per-observation hit rate,
\begin{equation}
    \xi_i = \frac{N^{\mathrm{hit}}_i}{N^{\mathrm{obs}}_i}
\end{equation}
which highlights persistent narrowband interferers independently of individual observing sessions.
Since true astrophysical signals experience a Doppler drift across observing days due to Earth's motion, they distribute across multiple frequency bins, yielding low normalized hit rates. In contrast, terrestrial RFI remains stationary in the topocentric frame. Therefore, accumulating uncorrected data naturally prevents true signals from being falsely flagged, effectively isolating persistent ground-based interference. 

The vast majority of frequency bins share a low, baseline hit rate. Consequently, channels dominated by persistent RFI stand out as extreme positive outliers. To identify these anomalous bins, we compute a robust Z-score on the distribution of normalized rates:
\begin{equation}
    Z_{\mathrm{robust},i} = \frac{ \xi_i - \mathrm{median}(\xi) }{ 1.4826 \times \mathrm{MAD} },
\end{equation}
\noindent
where MAD is the median absolute deviation of the set of rates. 
The factor 1.4826 makes MAD a consistent estimator of $\sigma$ under Gaussian statistics, following the standard convention of \citet{1990AJ....100...32B}; a similar median/MAD-based approach for RFI identification has recently been applied in other SETI narrowband searches (e.g., \citealt{2026AJ....171...78L}). 
The use of median-based statistics provides resilience against the strongly non-Gaussian structure produced by narrowband RFI, preventing
persistent interference from inflating the scale estimator. Frequency bins with
\(
Z_{\mathrm{robust},i} > 8
\)
are flagged as RFI-dominated and removed from subsequent analysis. This conservative threshold efficiently suppresses systematically contaminated channels while preserving the majority of the astrophysically viable frequency space.

\subsubsection{Multi-Beam Signal Validation}
Since the BLUSE pipeline on MeerKAT can simultaneously form up to 64 coherent beams within the field of view, we can compare the signal response across multiple spatial directions. If the same signal is detected in several beams at significantly different sky positions, it is likely to be of terrestrial origin. However, we note that a sufficiently strong astrophysical signal may leak into adjacent beams \citep{2025AJ....169..122T}.

Accurately modelling the detailed response of the synthesized beams is non-trivial and beyond the scope of this work; however, it represents an important direction for future study. In practice, we assume a simplified uniform sensitivity within each synthesized beam and a negligible response outside the synthesized beam. 

Under these assumptions, we implement a conservative spatial flagging criterion. Signals are paired across different beams if they share the same observation time and fall within a frequency tolerance of 1~Hz (using drift-corrected frequencies). We then classify these detections as RFI if their mutual angular separation exceeds three times the synthesized beam FWHM ($3 \times \theta_{\mathrm{syn}}$), as defined in Eq.~(\ref{eq:syn}).

\subsubsection{Visual Inspection}
For signals passing the spatial flagging criteria, we visually inspect the corresponding \texttt{stamp} files. Each \texttt{stamp} file contains per-antenna voltage data for the observation associated with the hit, allowing us to verify whether the candidate signal is consistently detected across the array.

Candidates are first evaluated by checking for the presence of similar hits within the same observation. For candidates with no accompanying similar hits, we then inspect the per-antenna voltage data: because a genuine astrophysical signal should appear across all participating antennas, signals detected in only a subset of the array are classified as local RFI. Further details regarding this verification process are provided in Section~\ref{sub:array_consistency}.

\subsection{Drift Rate Components from Galaxy Clusters}
\label{sub:drift-rate-components}
It is essential to assess whether any extragalactic accelerations could shift potential signals outside our drift rate search window. Although the search range of $\pm 10~\mathrm{Hz\,s^{-1}}$ is generous compared to known astrophysical contributions, here we examine the expected drift rate components from galaxy clusters to confirm that any plausible extraterrestrial signal would remain well within our drift rate search. 

To the best of our knowledge, this is the first study to conduct a technosignature search targeting galaxy clusters. In this section, we evaluate the expected drift rates of signals from extragalactic sources, 
considering four possible cluster-scale contributions: (1) cosmic acceleration, (2) bulk translational motion of the cluster, (3) rotation of the cluster as a whole, and (4) virial (orbital) motion of member galaxies. For each case, we estimate the characteristic acceleration and the corresponding frequency drift rate at a representative observing frequency of \(1\ \mathrm{GHz}\). We then consider separately, in Section~\ref{subsub:redshift_drift}, the drift produced by the transmitter's own local motion and how it is modified by cosmological redshift.

\subsubsection{Cosmic Acceleration}
The cosmological expansion is not steady: because the Hubble parameter evolves with time, the redshift of a comoving source drifts slowly. This effect, known as the Sandage--Loeb effect
\citep{1962ApJ...136..319S, 1998ApJ...499L.111L, 2012ApJ...761L..26D}, gives a
redshift drift 
\begin{equation}
\dot{z} = H_0 \left[ (1+z) - E(z) \right] ,
\end{equation}
where $E(z) = \sqrt{\Omega_{\rm m}(1+z)^3 + \Omega_{\Lambda}}$
for the flat $\Lambda$CDM cosmology adopted throughout this paper
(Section~\ref{sec:int}). At $z = 1$ this yields $\dot{z} \approx 5.4 \times 10^{-19}~\mathrm{s^{-1}}$. Because a fixed rest-frame frequency is observed at $\nu_{\rm obs} = \nu_{\rm rest}/(1+z)$, the corresponding drift rate at an observing frequency of $\nu_{\mathrm{obs}} = 1~\mathrm{GHz}$ is 
\begin{equation} 
 |\dot{\nu}| = \frac{\nu_{\mathrm{obs}}\,\dot{z}}{1+z}
\approx 3 \times 10^{-10}~\mathrm{Hz\,s^{-1}} .
\end{equation} This is more than ten orders of magnitude below our search window of $\pm 10~\mathrm{Hz\,s^{-1}}$, so the cosmological contribution is entirely negligible in the drift-rate budget of our sample.

\subsubsection{Bulk Translational Motion of the Cluster}

The bulk translational motion of a galaxy cluster represents the velocity of its center of mass relative to the Solar System barycenter. While typical peculiar velocities are of order $v \sim 10^3~\mathrm{km\,s^{-1}}$ \citep[e.g.,][]{2009MNRAS.392..743W} due to gravitational attraction toward nearby large-scale structures, the resulting frequency drift $\dot{\nu}$ depends strictly on the cluster's net acceleration $a$. Considering the typical gravitational acceleration produced by large-scale structure \citep[$a \sim 10^{-10}~\mathrm{m\,s^{-2}}$; e.g.,][]{2012PhR...521...95Q}, the drift rate for a signal at an observing frequency $\nu_{\mathrm{obs}}$ is: 

\begin{equation}
\begin{split}
\dot{\nu} = \nu_{\mathrm{obs}} \frac{a}{c} 
&\approx \nu_{\mathrm{obs}} \left( \frac{10^{-10}~\mathrm{m\,s^{-2}}}{3 \times 10^8~\mathrm{m\,s^{-1}}} \right) \\
&\approx \nu_{\mathrm{obs}} \cdot 3 \times 10^{-19}~\mathrm{s^{-1}} .
\end{split}
\end{equation}

For an observation at $\nu_{\mathrm{obs}} = 1~\mathrm{GHz}$, this yields a drift rate of $|\dot{\nu}| \sim 3 \times 10^{-10}~\mathrm{Hz\,s^{-1}}$. Over our integration time of 290~s, the cumulative frequency shift is $\sim10^{-7}~\mathrm{Hz}$, which is many orders of magnitude below the spectral resolution of our data (1~Hz). Consequently, this motion remains effectively constant in both magnitude and direction during an observation, producing a constant Doppler offset but no measurable frequency drift ($\dot{\nu} \approx 0$).




\subsubsection{Rotation of the Cluster as a Whole}
Some galaxy clusters exhibit evidence for coherent rotational motion of their member galaxies, with observed rotational amplitudes typically of order a few hundred $\mathrm{km\,s^{-1}}$ \citep[e.g.,][]{2007ApJ...662..236H,2017MNRAS.465.2616M}. As a conservative upper-limit estimate, taking $v_{\rm rot} \sim 300~\mathrm{km\,s^{-1}}$ and a characteristic cluster radius of $R \sim 1~\mathrm{Mpc}$, the corresponding acceleration scale is
\begin{equation}
a_{\rm rot} \sim \frac{v_{\rm rot}^2}{R} \simeq 3\times10^{-12}~\mathrm{m\,s^{-2}}.
\end{equation}
Only the line-of-sight component of this acceleration contributes to the observed Doppler frequency drift. Taking the line-of-sight component to be maximally comparable to the total acceleration, the corresponding drift rate at $1~\mathrm{GHz}$ is
\begin{equation}
|\dot{\nu}| \lesssim \frac{a_{\rm rot}}{c}\nu_{\mathrm{obs}} \sim 10^{-11}~\mathrm{Hz\,s^{-1}}.
\end{equation}
This is negligible compared with the drift rates induced by the Earth's motion. 

\subsubsection{Virial (Orbital) Motion of Member Galaxies}
In a virialized galaxy cluster, member galaxies have characteristic velocity dispersions of several hundred to approximately $1000~\mathrm{km\,s^{-1}}$ \citep[e.g.,][]{2013ApJ...767...15R}. For a characteristic cluster radius of $R \sim 1~\mathrm{Mpc}$ \citep[e.g.,][]{2012ARA&A..50..353K}, the associated acceleration scale derived from the virial theorem \citep[e.g.,][]{2008gady.book.....B} can be estimated as
\begin{equation}
a_{\rm char} \sim \frac{\sigma_v^2}{R}.
\end{equation}
Taking $\sigma_v \sim 1000~\mathrm{km\,s^{-1}}$ gives
\begin{equation}
 a_{\rm char} \lesssim 3\times10^{-11}~\mathrm{m\,s^{-2}}.
\end{equation}
Again taking the line-of-sight component to be maximally comparable to this characteristic acceleration, the corresponding frequency drift at $1~\mathrm{GHz}$ is
\begin{equation}
|\dot{\nu}| \lesssim \frac{a_{\rm char}}{c}\nu_{\mathrm{obs}} \sim 10^{-10}~\mathrm{Hz\,s^{-1}}.
\end{equation}

Over our $290~\mathrm{s}$ integration this corresponds to a cumulative
frequency shift of $\sim3\times10^{-8}~\mathrm{Hz}$, more than seven orders of magnitude
below our $\sim1~\mathrm{Hz}$ channel width, and it is likewise far smaller than the
drift-rate resolution of our search ($2.0\times10^{-3}$--$1.0\times10^{-2}~\mathrm{Hz\,s^{-1}}$).
Cluster-scale accelerations can therefore be safely neglected in our analysis.

\subsubsection{Redshift Suppression of Transmitter-Frame Drift}
\label{subsub:redshift_drift}

The Doppler drift of a narrowband signal is determined by the relative line-of-sight acceleration between the transmitter and observer. While host-body rotation and orbital motion can dominate the drift in Galactic technosignature searches \citep{2019ApJ...884...14S,2021NatAs...5.1158S}, the transmitter-side contribution is cosmologically suppressed for extragalactic targets. A rest-frame drift $\dot{\nu}_{\rm emit} = (\nu_{\rm emit}/c)a_{\parallel}$ is observed as
\begin{equation}
\label{eq:redshift_drift}
\dot{\nu}_{\rm obs} = \frac{\dot{\nu}_{\rm emit}}{(1+z)^2},
\end{equation}
because the emitted frequency is redshifted by a factor $(1+z)$ and the corresponding time interval is dilated by the same factor. At a fixed observed frequency $\nu_{\rm obs} = \nu_{\rm emit}/(1+z)$, this becomes
\begin{equation}
\label{eq:redshift_drift2}
\dot{\nu}_{\rm obs}
= \frac{\nu_{\rm obs}}{c}\frac{a_{\parallel}}{1+z}.
\end{equation}
Thus, at a fixed observed frequency and transmitter acceleration, the transmitter-induced drift is reduced by a factor of $(1+z)$ relative to an equivalent Galactic source, corresponding to factors of $1.75$--$2.6$ across our $z=0.75$--$1.6$ sample. In contrast, observer-side kinematics are local and are not subject to this cosmological suppression. Terrestrial motion can therefore contribute comparably to, or even dominate, the observed drift. For example, an Earth-analogue with $a_{\parallel}\simeq0.034~\mathrm{m\,s^{-2}}$ at $z=1$ would produce $\dot{\nu}_{\rm obs}\sim0.07~\mathrm{Hz\,s^{-1}}$ at our L-band center frequency, compared with $\sim0.15~\mathrm{Hz\,s^{-1}}$ from Earth's rotation.

Inverting Eq.~(\ref{eq:redshift_drift2}), reaching the edge of our
$\pm10~\mathrm{Hz\,s^{-1}}$ search window would require rest-frame line-of-sight
accelerations of $a_{\parallel}\sim4$--$10~\mathrm{m\,s^{-2}}$ across our observed
frequency and redshift range. Such accelerations correspond to extreme planetary
environments --- rotation periods of $\sim1.4$--$2.2$~h for an Earth-sized body (the
shorter end coinciding with the rotational break-up limit of an Earth-density body), or
orbits within $\sim0.025$--$0.04~\mathrm{AU}$ of a solar-mass star --- so our search range
amply covers ordinary planetary transmitters. We stress, however, that the scale relevant
to sensitivity is not the search range but the smearing threshold
$\dot{\nu}_{\mathrm{max}}$ (Section~\ref{subsub:transmitter_rate}): the intrinsic drift of
such a transmitter falls below $\dot{\nu}_{\mathrm{max}}$ and would incur negligible loss,
but our $|\dot{\nu}| > 0.2~\mathrm{Hz\,s^{-1}}$ cut removes precisely that regime, so the
surviving population necessarily has $\eta_{\rm drift} < 1$ in the UHF band.

\subsection{Propagation Effects in Extragalactic SETI}
\label{sub:propagation}

To complement the kinematic effects discussed in Section~\ref{sub:drift-rate-components}, we also consider propagation effects over cosmological distances. For unpulsed, narrowband continuous-wave signals, scattering by turbulent plasma can broaden an intrinsically narrow spectral feature. The strength of this scattering is characterized by the scattering measure,
\begin{equation}
{\rm SM} \equiv \int C_n^2\,dl,
\end{equation}
where $C_n^2$ describes the amplitude of electron-density fluctuations and depends on the assumed turbulence spectrum and its outer scale \citep{1991ApJ...376..123C}.

Unlike Galactic SETI, an extragalactic signal traverses cosmological distances through the intergalactic medium (IGM), as well as potentially passing through intracluster or intragroup plasma. Although these path lengths are large, the mean electron density of the diffuse IGM is extremely low, $n_e\sim10^{-7}\,\mathrm{cm}^{-3}$ \citep{2020Natur.581..391M}. Scattering by the diffuse IGM is therefore expected to be weak, although denser structures such as galaxy clusters and filaments can provide enhanced scattering along particular sight lines \citep{2013ApJ...776..125M,2018ApJ...865..147Z}. For the sight lines considered here, we therefore expect the dominant propagation effects to arise from the turbulent interstellar media of the host galaxy and the Milky Way, although enhanced scattering may occur for sight lines intersecting dense intracluster structures. Interstellar scattering and scintillation are known to affect the detectability of narrowband technosignatures \citep{1991ApJ...376..123C,2023ApJ...952...46B}.

A potentially more important effect occurs much closer to the transmitter. Turbulence in the host star's interplanetary medium (Exo-IPM) can broaden an intrinsically narrowband signal before it leaves the planetary system. Recent modeling indicates that stellar-wind turbulence and transient events such as coronal mass ejections can produce substantial spectral broadening, particularly for close-in planets and active M-dwarf systems \citep{2026ApJ...999..210G}. At $\sim1$~GHz, broadening of $\gtrsim10$~Hz can occur for a substantial fraction of simulated systems, with the effect becoming even stronger at lower frequencies \citep{2026ApJ...999..210G}. Observations of spacecraft radio links within our own Solar System independently demonstrate that turbulent solar-wind plasma can produce measurable spectral broadening, particularly near solar conjunctions \citep{2009RaSc...44.3003M}.

Because our search pipeline is optimized for unresolved ($\sim1$~Hz)
drifting signals, our quoted sensitivity window strictly applies to configurations in
which propagation-induced broadening is small compared with the instrumental spectral
resolution. Broadening by Exo-IPM scattering reduces the recovered peak S/N, so both
$\mathrm{EIRP}_{\min}$ and $\mathrm{EIRP}_{\max}$ scale upward by the same factor: the
window slides toward higher transmitter powers rather than simply losing its faint end.
Future extragalactic SETI surveys may benefit from width-aware matched filtering or
multi-width searches to recover such broadened signals.

\section{Results and Discussion}
\label{sec:results_discussion}

After applying the full RFI mitigation pipeline detailed in Section~\ref{sub:rfi-mitigation} to the initial 6,336,025 hits, we evaluated the cumulative effectiveness of each filtering stage (see Figure~\ref{fig:flowchart}). 
The non-zero drift rate filter served as the primary stage of data reduction,
removing 5{,}743{,}397 hits (90.6\%) and retaining the 592{,}628 detections (9.4\%)
that exhibited motion relative to the topocentric frame.
Subsequent thresholding using the 10 $<$ S/N $<$ 40 criterion removed a further 250{,}015 hits (3.9\%), and the excision of documented terrestrial frequency bands removed 291{,}730 more (4.6\%), leaving 50{,}883. The robust Z-score analysis then removed 47{,}636 hits (0.75\%) associated with persistent narrowband interferers, and multi-beam spatial validation rejected 2{,}056 hits (0.03\%) due to spatial inconsistency across the MeerKAT array. Finally, a manual review of the remaining 1,191 hits (0.02\% of the initial total) was conducted. 
Consistent with the diagnostic criteria for CASE~1 and CASE~2 (Section~\ref{sub:array_consistency}), 100\% of these remaining candidates were classified as anthropogenic RFI or instrumental artifacts, resulting in zero surviving technosignature candidates.

\subsection{Performance of Full-Array Consistency and Multi-Beam Validation}
\label{sub:array_consistency}

Our analysis highlights the specific advantages of utilizing a large-scale array for technosignature searches, particularly regarding the robustness of RFI mitigation. During the visual inspection phase, we identified two primary diagnostic cases that proved sufficient to characterize and reject the vast majority of surviving interference in our dataset. CASE~1 and CASE~2 examples are illustrated in Figs.~\ref{fig:appendix_case1} and~\ref{fig:appendix_case2} in Appendices~\ref{sec:appendix1} and~\ref{sec:appendix2}.

\textbf{CASE~1: Multi-Beam Frequency Inconsistency.}  
An identical signal---with a slight frequency offset exceeding our 1\,Hz matching
tolerance---appears elsewhere in the observation, at an angular separation exceeding
$3\,\theta_{\mathrm{syn}}$. Because the offset exceeds the tolerance, such pairs are not
matched by the automated spatial flagging of Section~\ref{sub:rfi-mitigation} and survive
to the visual-inspection stage. This test uses only the hit positions and frequencies; no
per-antenna voltage inspection is required.
This behavior is characteristic of satellite-borne or other sky-propagating RFI. Physically, this frequency discrepancy arises from the relative topocentric Doppler shift. While an astrophysical source is effectively at infinity, resulting in a consistent frequency across the array (after standard barycentric correction), a satellite moves at several kilometers per second relative to the ground stations. This high angular velocity, combined with the satellite's proximity, results in a rapidly changing line-of-sight velocity. Consequently, the observed frequency $\nu_{\mathrm{obs}}$ shifts over short intervals or across different baselines, whereas a true technosignature from a distant stellar system would maintain a stable, predictable drift rate consistent with the Earth's rotation and the source's radial acceleration.

\textbf{CASE~2: Cross-Antenna Validation.} A signal appears within the S/N criterion across a limited number of synthesized beams (in our case, within three synthesized beam-widths), but is not present in the voltage data from all antennas. Such features originate from local or near-field interference within the array environment and can be confidently rejected.

Across the 32 observations subjected to full visual inspection, obvious RFI (signals immediately recognizable as anthropogenic, without requiring CASE~1 or CASE~2) accounted for the majority of rejected hits (774 of 1191 hits, $\approx65\%$). Of the remaining hits, CASE~1 was invoked roughly twice as often as CASE~2 (272 vs.\ 145 hits; $\approx23\%$ vs.\ $\approx12\%$ of the total), though both were applied in a similar number of distinct observations (10 and 9 of 32, respectively). In practice, we apply these diagnostics hierarchically: non-obvious hits are first evaluated under CASE~1, with CASE~2 acting as a secondary check for unresolved signals. Thus, CASE~1's higher usage simply reflects its role as the primary filter, rather than implying CASE~2 is less applicable; CASE~2 specifically targets the more stubborn residual interference. We caution, however, that raw hit counts remain an imperfect proxy for the underlying amount of interference, as a single strong RFI source can generate numerous hits in one observation but only a few in another.

These diagnostics are conceptually straightforward and could, in principle, be incorporated into future technosignature pipelines. As our statistics suggest, an automated implementation of the CASE~1 criterion is a particularly promising first target for future pipelines, with CASE~2 retained as a secondary check for the more ambiguous residual cases. 
Automated approaches---such as machine-learning methods capable of identifying similarities in signal morphology that remain robust against small frequency offsets---may further improve the efficiency and reliability of RFI rejection. Such developments would naturally complement the existing Breakthrough Listen processing framework and represent a promising direction for future enhancement.

\subsection{Stellar Mass in Galaxy Clusters}
\label{sub:stellarmass}

To quantify the statistical significance of our null result and derive a
meaningful constraint on the prevalence of technosignatures, it is necessary to
estimate the total search payload in terms of stellar mass within each cluster.
Assuming that the probability of a technosignature occurring is proportional to
the number of stars, we estimate the total stellar mass, $M_{\star}$, for each
cluster using the $M_{\star}$--$M_{500}$ scaling relation provided by
\citet{2018MNRAS.478.3072C}. The required halo masses $M_{500}$ are obtained
from the cluster catalog of \citet{2022MNRAS.513.3946W}, which provides values
calibrated against 500 times the critical density, $M_{500\mathrm{c}}$.
The \citet{2018MNRAS.478.3072C} stellar mass scaling relation
was calibrated assuming $H_0 = 68~{\rm km}~{\rm s}^{-1}~{\rm Mpc}^{-1}$ and
$\Omega_{\rm m} = 0.304$; the small difference in $\Omega_{\rm m}$ from our adopted value
($0.30$) has a negligible effect on the derived masses, and we correct for the
$H_0$ difference by rescaling their pivot mass by $h_{\rm C18}/h = 0.68/0.70$. 
We note that possible systematic uncertainties arising from the selection
differences between SZ-selected and optically selected samples are expected to
be within $\lesssim 10$--$20\%$; consequently, such variations do not
significantly alter our primary conclusions \citep{2018MNRAS.478.3072C}.

We further decompose $M_{\star}$ into three spatial components to account for partial beam coverage: the brightest cluster galaxy (BCG), satellite galaxies, and intracluster light (ICL). Using the relation from \citet{2025A&A...704A.110C}, we first estimate the BCG mass ($M_{\star,\mathrm{BCG}}$). The satellite mass is then $M_{\star,\mathrm{sat}} = M_{\star} - M_{\star,\mathrm{BCG}}$,
and the ICL mass is $M_{\star,\mathrm{ICL}} = 0.097\,M_{\star,\mathrm{sat}}$
\citep{2022MNRAS.514.2692C}. The total stellar mass including ICL, $M_{\star,\mathrm{total}} = M_{\star,\mathrm{sat}} + M_{\star,\mathrm{BCG}} + M_{\star,\mathrm{ICL}}$,
is listed in Table~\ref{tab:stellarmass}. Because these three components are sampled
differently by our pointings, we combine them with the coverage fractions derived below. 

An analytical challenge arises because each cluster was only partially sampled
due to the inherent constraint of the commensal observing mode. Specifically,
the total area observed depends directly on the number of synthesized beams ($N_{\rm beam}$ in Tables~\ref{tab:galaxy_cluster_uhf} and~\ref{tab:galaxy_cluster_l}) 
 that fell within the cluster radius during a given session. To derive a reliable estimate of the total stellar mass actually
surveyed, we must account for this incomplete spatial coverage. 
We determine the fractional geometric area coverage ($f_{\rm cov}$ in Tables~\ref{tab:galaxy_cluster_uhf} and~\ref{tab:galaxy_cluster_l}) 
for each cluster based on the synthesized beam
geometry and the specific pointing offset relative to the cluster center.

To calculate the fraction of the stellar population captured within this geometric coverage, we adopt the assumption --- supported by direct observational measurements of the
radial distribution of cluster member galaxies \citep{2004ApJ...610..745L,
2012MNRAS.423..104B} --- 
that the radial distribution of cluster galaxies follows a
Navarro--Frenk--White (NFW) galaxy density profile \citep{1997ApJ...490..493N}:
\begin{equation}
    \rho(r) = \frac{\rho_0}{\frac{r}{r_{\mathrm{s}}}
    \left( 1 + \frac{r}{r_{\mathrm{s}}} \right)^2},
\end{equation}
where $\rho_0$ is the characteristic density and $r_{\mathrm{s}}$ is the scale
radius. We adopt a representative concentration parameter of $c_{500} \equiv
r_{500}/r_{\mathrm{s}} = 3$. To compensate for the spatial incompleteness
inherent in commensal pointing offsets, we define an NFW-weighted coverage
fraction, $f_{\mathrm{NFW}}$, via a numerical mesh-grid integration. In this approach, the cluster area within $r_{500}$ is discretized into a high-resolution grid, where each cell is assigned a weight based on the
projected NFW surface density profile. This weighting reflects the expected radial distribution of the stellar population. 

By summing the weights of all grid cells situated within the cumulative footprint of the $N_{\rm beam}$ synthesized beams, we derive this fractional coverage, $f_{\mathrm{NFW}}$, separately for each band (see the $f_{\mathrm{NFW}}$ column in Tables~\ref{tab:galaxy_cluster_uhf}
and~\ref{tab:galaxy_cluster_l}).

Unlike the satellite and ICL components, which are spatially extended and
can be apportioned by the NFW weighting, the BCG is a single object at the cluster centre:
it is either covered by our beams or it is not. We therefore treat it with a binary
indicator $I_{\mathrm{BCG}}$, equal to unity when the cluster centre falls within our
footprint and zero otherwise, giving
\begin{equation}
\label{eq:msearched}
M_{\star,\mathrm{searched}} = (M_{\star,\mathrm{sat}} + M_{\star,\mathrm{ICL}})\,f_{\mathrm{NFW}}
+ I_{\mathrm{BCG}}\,M_{\star,\mathrm{BCG}}.
\end{equation}

Our $M_{\star,\mathrm{searched}}$ estimate assumes a continuous NFW mass distribution, but actual galaxies are discrete objects subject to Poisson noise. 
The expected number of cataloged galaxies within our footprint,
$N_{\mathrm{gal,searched}} = (N_{\rm gal}-1)\,f_{\mathrm{NFW}} + I_{\rm BCG}$
\citep{2022MNRAS.513.3946W}, ranges from 0.06 to 5.0 (median $\sim1.6$). As with
$M_{\star,\mathrm{searched}}$, the BCG is counted through $I_{\rm BCG}$ rather
than by the NFW weighting, since its position at the cluster centre determines
unambiguously whether it was observed. Because about a third of our targets
(6 of 19 band-target combinations) have $N_{\mathrm{gal,searched}} < 1$, there is
up to a $\sim 94\%$ probability that the most sparsely covered cluster contains
zero member galaxies despite a formally nonzero $f_{\mathrm{NFW}}$. While this
indicates significant shot noise per individual pointing, summing these
expectations globally yields 18.7 (UHF) and 13.6 (L-band) effective galaxies
(see Table~\ref{tab:fractional_upper_limits}). This corresponds to an aggregate
relative Poisson uncertainty ($1/\sqrt{N_{\mathrm{gal,searched}}}$) of
$\approx 23\%$ (UHF) and $\approx 27\%$ (L).

\begin{deluxetable*}{lcccccc}
\tablecaption{Stellar Mass Decomposition of Galaxy Clusters \label{tab:stellarmass}}
\tablehead{
\colhead{Cluster} & \colhead{$M_{\star,\rm total}$} & \colhead{$M_{\star,\rm sat}$} &
\colhead{$M_{\star,\rm BCG}$} & \colhead{$M_{\star,\rm ICL}$} & \colhead{$I_{\rm BCG}$} &
\colhead{$M_{\star,\rm searched}$} \\
\colhead{} & \colhead{($10^{11}\,M_\odot$)} & \colhead{($10^{11}\,M_\odot$)} &
\colhead{($10^{11}\,M_\odot$)} & \colhead{($10^{11}\,M_\odot$)} & \colhead{} &
\colhead{($10^{11}\,M_\odot$)}
}
\startdata
J002220.7$-$415101 & 21.49 & 17.74 & 2.02 & 1.72 & 0 &  3.51 \\
J002236.8$-$421734 & 12.66 & 10.67 & 0.95 & 1.04 & 1 &  2.20 \\
J002344.4$-$422555 & 13.52 & 11.27 & 1.16 & 1.09 & 1 &  3.23 \\
J002410.2$-$261138 & 11.35 &  9.35 & 1.09 & 0.91 & 0 &  0.12 \\
J002415.7$-$261952 & 10.54 &  8.52 & 1.19 & 0.83 & 0 &  0.26 \\
J002418.3$-$421305 & 16.16 & 13.57 & 1.27 & 1.32 & 1 &  2.69 \\
J002429.2$+$001044 & 15.15 & 12.34 & 1.62 & 1.20 & 0 &  1.69 \\
J002431.6$+$000440 & 10.26 &  8.42 & 1.02 & 0.82 & 1 &  3.86 \\
J002432.6$+$000736 & 10.92 &  8.98 & 1.07 & 0.87 & 0 &  0.67 \\
J002438.6$-$420215 & 11.09 &  9.03 & 1.18 & 0.88 & 1 &  2.25 \\
J002444.5$-$252714 & 11.25 &  9.26 & 1.08 & 0.90 & 0 &  0.20 \\
J002445.1$-$262639 & 11.38 &  9.21 & 1.28 & 0.89 & 0 &  2.24 \\
J002446.3$-$260507 & 11.87 &  9.75 & 1.17 & 0.95 & 0 / 0 & 1.41 / 1.15$^{a}$ \\
J002452.4$-$421441 & 26.34 & 21.54 & 2.71 & 2.09 & 0 &  0.27 \\
J002520.6$+$000402 & 19.38 & 15.92 & 1.92 & 1.54 & 0 &  0.25 \\
J002522.1$-$262829 & 12.05 & 10.05 & 1.03 & 0.98 & 1 &  1.92 \\
J002535.2$-$263825 & 14.68 & 11.98 & 1.54 & 1.16 & 0 &  3.89 \\
J002611.8$-$264349 & 13.68 & 11.15 & 1.44 & 1.08 & 1 &  4.71 \\
\enddata
\tablecomments{$M_{\star,\rm total} = M_{\star,\rm sat} + M_{\star,\rm BCG} + M_{\star,\rm ICL}$; $M_{\star,\rm searched}$ is computed from Eq.~(\ref{eq:msearched}). $I_{\rm BCG}$ is an indicator of whether the galaxy cluster center was observed (i.e., $I_{\rm BCG}=1$ if the BCG position falls within our pointing footprint, and 0 otherwise). $^{a}$J002446.3$-$260507 was observed in both bands; the two values give $M_{\star,\rm searched}$ for L and UHF, respectively (see Tables~\ref{tab:galaxy_cluster_uhf} and~\ref{tab:galaxy_cluster_l}).}
\end{deluxetable*}

\subsection{SETI Figures of Merit (FoM)}
\label{sub:fom}

\subsubsection{Transmitter Fraction Upper Limit}
\label{sub:upperlimit}
Across our 18 galaxy-cluster targets, we detected no
technosignature candidates that satisfied our RFI mitigation criteria. Following the statistical framework of \citet{2024AJ....167...10C}, we treat the number of
detections as a Poisson process with a mean of:
\begin{equation}
\mu = f \, N_{\rm eff},
\end{equation}
where \(f\) represents the fraction of the surveyed population (clusters, galaxies, or stars) hosting at least one detectable transmitter, and \(N_{\rm eff}\) is the effective number of independent targets surveyed. For a one-sided 95\% confidence interval with zero detections, the Poisson upper limit is \(\mu_{95} = -\ln(0.05) \approx 3.00\).

At the cluster level, we treat the two frequency bands separately,
since the UHF and L-band observations cover different numbers of
clusters ($N_{\rm cl,UHF}=10$, $N_{\rm cl,L}=9$; see
Table~\ref{tab:galaxy_cluster_uhf} and Table~\ref{tab:galaxy_cluster_l})
with different coverage fractions and sensitivities. This yields
\begin{equation}
f_{\rm tr,95}^{\rm UHF} = \frac{\mu_{95}}{N_{\rm cl,UHF}} = \frac{3.00}{10} \approx 0.30,
\end{equation}
\begin{equation}
f_{\rm tr,95}^{\rm L} = \frac{\mu_{95}}{N_{\rm cl,L}} = \frac{3.00}{9} \approx 0.33,
\end{equation}
implying that no more than $\sim$30\% (UHF) and $\sim$33\% (L) of
galaxy clusters in our sample host a detectable, continuous narrowband
transmitter brighter than our survey sensitivity in the respective band.

To provide a more granular constraint at the level of individual
galaxies, we use the NFW-weighted number of member galaxies
effectively searched in each band, $N_{\rm gal,searched}$, computed
from the cluster richness reported in the parent catalog
\citep{2022MNRAS.513.3946W}, the NFW coverage fraction $f_{\rm NFW}$, and the BCG indicator $I_{\rm BCG}$
(see Table~\ref{tab:galaxy_cluster_uhf} and
Table~\ref{tab:galaxy_cluster_l}). Summing over all clusters observed
in each band gives $N_{\rm gal,searched}^{\rm UHF} = 18.7$ and
$N_{\rm gal,searched}^{\rm L} = 13.6$. Interpreting the Poisson mean
as $\mu = f_{\rm gal} N_{\rm gal,searched}$, the same 95\% upper limit
gives
\begin{equation}
f_{\rm gal,95}^{\rm UHF} = \frac{3.00}{18.7} \approx 0.16,
\end{equation}
\begin{equation}
f_{\rm gal,95}^{\rm L} = \frac{3.00}{13.6} \approx 0.22.
\end{equation}
This indicates that fewer than 
{$\sim$16\% (UHF) and $\sim$22\% (L) 
of the member galaxies effectively searched within our surveyed clusters
host a continuous narrowband transmitter exceeding our EIRP threshold.

Finally, at the level of individual stars, we sum $N_{\star,\rm searched}$
(Table~\ref{tab:galaxy_cluster_uhf} and Table~\ref{tab:galaxy_cluster_l})
over all clusters observed in each band, giving
$N_{\star,\rm searched}^{\rm UHF} \approx 1.9\times10^{12}$ and
$N_{\star,\rm searched}^{\rm L} \approx 1.8\times10^{12}$ stars.
Interpreting the Poisson mean as $\mu = f_{\star} N_{\star,\rm searched}$,
the same 95\% upper limit gives
\begin{equation}
f_{\star,95}^{\rm UHF} = \frac{3.00}{1.9\times10^{12}} \approx 1.6\times10^{-12},
\end{equation}
\begin{equation}
f_{\star,95}^{\rm L} = \frac{3.00}{1.8\times10^{12}} \approx 1.7\times10^{-12}.
\end{equation}
This indicates that fewer than $\sim1.6\times10^{-12}$ (UHF) and
$\sim1.7\times10^{-12}$ (L) of the stars effectively searched within
our surveyed clusters host a continuous narrowband transmitter
exceeding our EIRP threshold. The cluster- and galaxy-level upper
limits derived above are summarized in
Table~\ref{tab:fractional_upper_limits}, while the corresponding
star-level values are summarized in Table~\ref{tab:result}.

\begin{deluxetable}{lcc}
\tablecaption{Cluster- and Galaxy-Level 95\% Confidence Upper Limits on Transmitter Fraction \label{tab:fractional_upper_limits}}
\tablehead{
\colhead{Target / Frequency} & \colhead{Effective $N$} & \colhead{95\% Upper Limit ($f_{95}$)}
}
\startdata
Cluster (UHF-band) & 10 & $0.30$ (30\%) \\
Cluster (L-band)   & 9  & $0.33$ (33\%) \\
Galaxy (UHF-band)  & 18.7 & $0.16$ (16\%) \\
Galaxy (L-band)    & 13.6 & $0.22$ (22\%) \\
\enddata
\tablecomments{Upper limits are calculated assuming a Poisson process with zero detections at the 95\% confidence level ($\mu_{95} = -\ln(0.05) \approx 3.00$). The effective $N$ for galaxies is computed from unrounded $f_{\rm NFW}$ values and may therefore differ in the last digit from the sum of the rounded per-cluster values listed in Tables~\ref{tab:galaxy_cluster_uhf} and~\ref{tab:galaxy_cluster_l}. }
\end{deluxetable}

\subsubsection{CWTFM}
\label{subsub:CWTFM}

To standardize comparisons between SETI surveys with varying sensitivity, frequency, bandwidth, and target counts, \citet{2017ApJ...849..104E} introduced the CWTFM. 
The CWTFM quantifies a survey's capacity to exclude technosignatures as:
\begin{equation}
\mathrm{CWTFM} = \zeta_{\rm AO} \, \frac{\mathrm{EIRP}_{\min}}{N_{\star}\,\nu_{\rm rel}},
\end{equation}
where $\mathrm{EIRP}_{\min} = 4 \pi d_{\rm L}^2 F_{\min}$ is the minimum detectable isotropic power. 
Here, $F_{\min}$ is the minimum detectable flux density given by Eq.~(\ref{eq:radiometer}), $d_{\rm L}$ is the luminosity distance to the cluster, and $N_{\star}$ is the number of effectively surveyed stars.
The fractional bandwidth is defined as $\nu_{\rm rel} = \Delta\nu_{\rm tot}/\nu_{\rm mid}$, where $\Delta\nu_{\rm tot}$ represents the total bandwidth searched and $\nu_{\rm mid}$ is the center frequency of the observation. 
The normalization constant $\zeta_{\rm AO}$ is defined such that $\mathrm{CWTFM}=1$ for a reference search of 1,000 targets at $\nu_{\rm rel}=0.5$ capable of detecting an Arecibo-class ($10^{13}$~W) transmitter, giving $\zeta_{\rm AO} = 5\times10^{-11}~\mathrm{W^{-1}}$. Since $\nu_{\rm rel}$ is a fractional bandwidth, the CWTFM is dimensionless.

Since the CWTFM scales inversely with both stellar count and
fractional bandwidth, \textit{smaller} values represent more
\textit{stringent} astrophysical constraints. We report CWTFM values
of $1.1 \times 10^6$ (UHF) and $2.2 \times 10^6$ (L) (see
Table~\ref{tab:result}). For extragalactic surveys, CWTFM values
naturally scale higher than the Arecibo-based reference
($\mathrm{CWTFM}=1$) due to the extreme $\text{EIRP}_{\min}$ required
to detect signals across cosmological distances. However, driven by
the immense stellar populations effectively searched in each band
($N_{\star} \approx 1.9 \times 10^{12}$ for UHF and $1.8 \times
10^{12}$ for L), our results represent some of the most stringent constraints on the prevalence of high-power transmitters to date.

\begin{table}[t]
\centering
\caption{Survey Summary}
\label{tab:result}
\begin{tabular}{lcccc}
\hline\hline
Band & Frequency & $N_{\star, \mathrm{searched}}$ & $f_{\star,95}$ Limit & CWTFM \\
 & (MHz) & ($10^{12}$) & ($10^{-12}$) & ($10^{6}$) \\
\hline
UHF & 544--1088 & 1.9 & 1.6 & 1.1 \\
L   & 856--1712 & 1.8 & 1.7 & 2.2 \\
\hline
\end{tabular}
\tablecomments{
$N_{\star, \mathrm{searched}}$ is estimated by converting the observed stellar mass into an equivalent number of solar-mass stars, assuming a characteristic stellar mass of $1\,M_{\odot}$. CWTFM values are calculated from the maximum $\mathrm{EIRP}_{\min}$ of observed targets within each frequency range. 
}
\end{table}

\subsubsection{Survey Efficiency and Parameter Space}
\label{subsub:transmitter_rate}
While CWTFM serves as a standardized ranking that incorporates sensitivity, we also evaluate the survey efficiency using the transmitter rate, defined as $1 / (N_{\star} \nu_{\rm rel})$. 
This metric represents the survey-dependent component of the CWTFM---specifically isolating the sheer volume of targets and fractional bandwidth coverage---without the arbitrary Arecibo normalization or distance-dependent power limits. 
As shown in Fig.~\ref{fig:transmitter_rate}, plotting the logarithm of the transmitter rate against $\mathrm{EIRP}_{\min}$ allows for an intuitive visual comparison of survey parameter space.
Despite the high minimum detectable power necessitated by the extragalactic distances of our targets, the massive stellar population ($N_{\star}$) provided by galaxy clusters allows us to achieve some of the most stringent limits to date on transmitter rate.
Specifically, our UHF- and L-band observations establish limits at
$(\log_{10}(\mathrm{EIRP}_{\min}/[\mathrm{W}]),\,\log_{10}(\text{transmitter rate})) \approx (28.45,\,-12.09)$ (UHF) and $\approx (28.71,\,-12.08)$ (L), effectively probing the population of Type~II civilizations.

The $\mathrm{EIRP}_{\min}$ values quoted here and in Tables~\ref{tab:galaxy_cluster_uhf} and~\ref{tab:galaxy_cluster_l} correspond to the ideal case of $\eta_{\mathrm{drift}} = 1$ in Eq.~(\ref{eq:radiometer}), assuming a signal's full power is captured within a single time-frequency resolution cell. Following \citet{2021AJ....161...55M}, this holds for $|\dot{\nu}| \leq \dot{\nu}_{\mathrm{max}} = \Delta\nu / \Delta T$, where $\Delta\nu$ is the fine spectral resolution and $\Delta T$ the accumulation length of the dynamic spectra (Section~\ref{sub:rfi-mitigation}), yielding $\dot{\nu}_{\mathrm{max}} \approx 0.13\mathrm{\,Hz\,s^{-1}}$ (UHF-band) and $\approx 0.32\mathrm{\,Hz\,s^{-1}}$ (L-band) for our integration parameters. 
We emphasize that while \texttt{seticore} searches out to $\pm 10\mathrm{\,Hz\,s^{-1}}$, drift rates exceeding $\dot{\nu}_{\mathrm{max}}$ suffer from intra-accumulation smearing prior to the dedoppler search. Because this cross-row summation operates on already-detected power spectra, our spatial coherent beamforming does not correct for this temporal smearing. 
For $|\dot{\nu}| > \dot{\nu}_{\mathrm{max}}$, the empirical dechirping efficiency scales as $\eta_{\mathrm{drift}} \approx \dot{\nu}_{\mathrm{max}}/|\dot{\nu}|$ \citep{2021AJ....161...55M}. Consequently, our sensitivity limits degrade by a factor of a few at $|\dot{\nu}| \approx 1\mathrm{\,Hz\,s^{-1}}$ and scale up significantly towards our $\pm 10\mathrm{\,Hz\,s^{-1}}$ boundaries. Because our drift rate cut ($|\dot{\nu}| > 0.2\mathrm{\,Hz\,s^{-1}}$) lies above
$\dot{\nu}_{\mathrm{max}}$ in the UHF band, no surviving UHF detection lies in the ideal $\eta_{\mathrm{drift}} = 1$ regime, and the
quoted UHF EIRP$_{\min}$ and EIRP$_{\max}$ values are both optimistic by at least a factor
of $\sim 1.6$. 

It is crucial to contextualize the physical and geometric implications of these statistical limits. Maintaining a continuous, isotropic radio emission at an EIRP of $\gtrsim 10^{28}\,\mathrm{W}$ presents severe thermal management and engineering challenges for any civilization, a challenge also discussed in the context of extragalactic beacons by \citet{2017AJ....153..110G} and \citet{2024AJ....167...10C}. To achieve such staggering effective isotropic radiated powers in practice, a transmitter would likely rely on extremely high-gain antennas, resulting in a correspondingly small beam solid angle (i.e., highly collimated emission). Consequently, our derived upper limit on the per-star transmitter fraction ($f_{\star,95}$) should not be interpreted strictly as the absolute abundance of advanced civilizations. Rather, it represents a convolution of the intrinsic occurrence rate of advanced civilizations, the fraction employing continuous high-power beacons, and the geometric probability that such a narrowly collimated beam intersects our line of sight (M. A. Garrett 2026, private communication).

Furthermore, as demonstrated by the energy economics of cost-optimized, pulsed interstellar beacons \citep{2010AsBio..10..491B}, advanced civilizations seeking to mitigate these enormous energy costs would strongly prefer highly directional, sweeping, or pulsed emissions. Such signals would appear to observers as rare, intermittent radio transients---phenomenologically resembling FRB-like events---rather than the continuous narrowband beacons targeted by our current integration strategy.

While these physical constraints suggest that continuous isotropic emitters may be rare, they do not preclude their existence. Given that galaxy clusters provide an unprecedented number of stellar systems ($N_{\star} \sim 10^{12}$), such surveys remain one of the most effective ways to place empirical bounds on these extreme technospheres. Furthermore, this work establishes a baseline for future searches that may incorporate pulse-detection algorithms to target the ``transient'' scenarios mentioned above.

 \begin{figure*}
    \centering
    \hspace*{1cm}
    \includegraphics[width=0.95\linewidth]{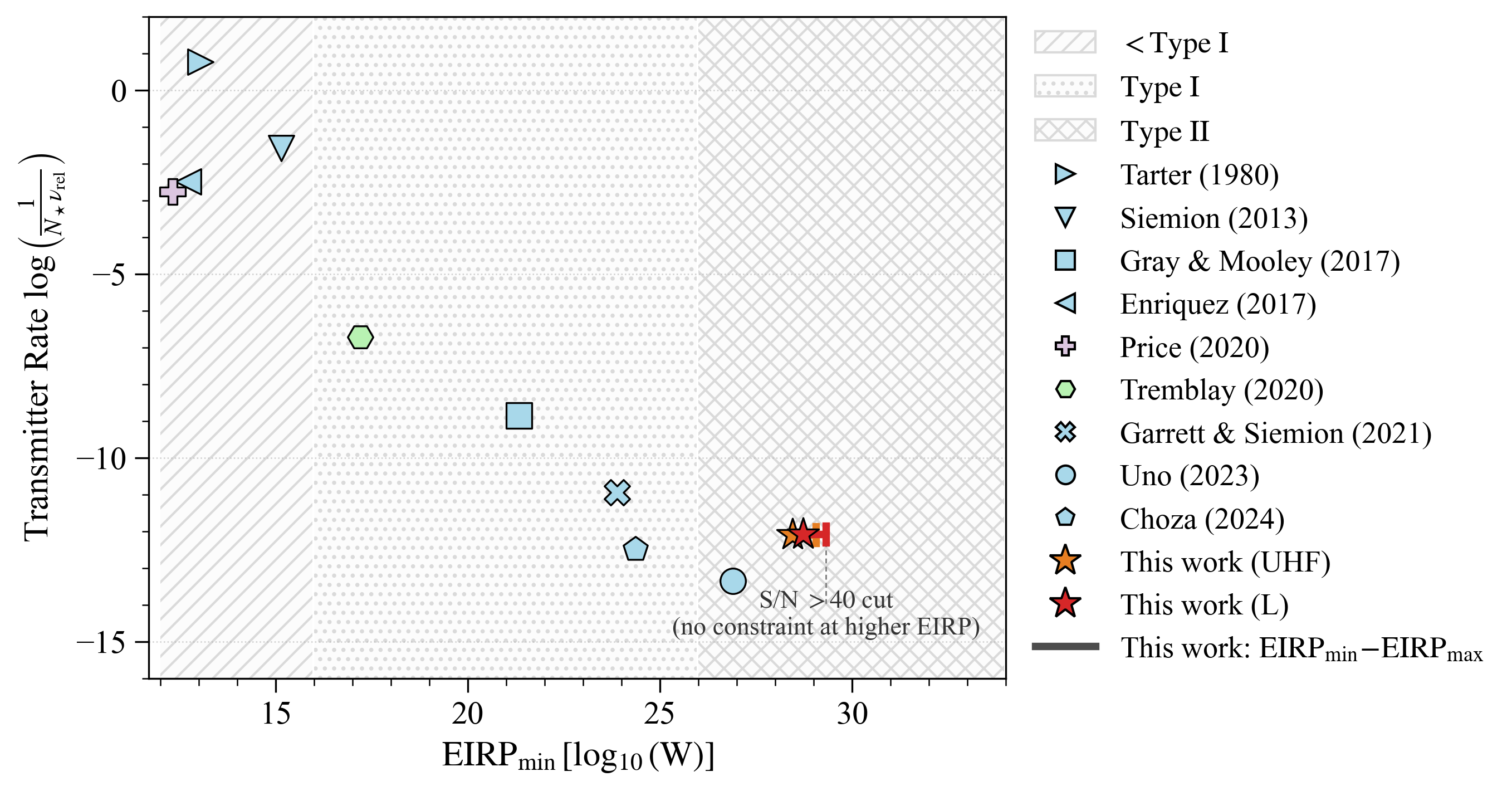}
    \caption{Transmitter-rate limits from this work (red star) compared with previous narrowband SETI surveys.  
    The two horizontal segments (L- and UHF-band) each span EIRP$_{\min}$--EIRP$_{\max}$ for the least sensitive target in that band; the upper bound reflects an S/N$>$40 cut used for RFI rejection, above which our sensitivity to bright transmitters is reduced. This EIRP$_{\max}$ threshold is target-dependent, ranging from $\sim3\times10^{28}$ to $\sim2\times10^{29}$~W across our full sample (Table~\ref{tab:galaxy_cluster_uhf} for UHF, Table~\ref{tab:galaxy_cluster_l} for L). } 
    \label{fig:transmitter_rate}
\end{figure*}
\section{Conclusion}
\label{sec:con}

We present the first systematic search for narrowband technosignatures toward galaxy clusters, utilizing the MeerKAT telescope in a commensal mode with the BLUSE backend. 
Our survey captured 18 clusters at redshifts
$z = 0.75$--$1.6$, representing a total stellar population of approximately 
$1.9\times10^{12}$ (UHF) and
$1.8\times10^{12}$ (L) 
stars effectively searched after accounting for beam coverage and the expected NFW
galaxy density profile.
From an initial dataset of 6.3 million hits, no signals survived our comprehensive RFI mitigation pipeline.  This process systematically applied drift rate selection, S/N filtering, and frequency-domain excision of persistent interference, followed by multi-beam spatial analysis and visual inspection of per-antenna voltage data to ensure full-array consistency.

Our non-detection places some of the most stringent constraints to date on the prevalence of high-power, continuous technosignatures within galaxy clusters.
We derive a $95\%$ confidence upper limit on the per-star transmitter fraction of 
$f_{\star,95} \approx 1.6\times10^{-12}$
(UHF) and $1.7\times10^{-12}$ (L) over the respective frequency ranges (see Table~\ref{tab:result}). 
This implies that fewer than about two in a trillion stars effectively sampled in our cluster fields host a detectable emitter directed toward Earth during the observation period. 
On cluster scales, this corresponds to an upper limit of 
$f_{\rm tr,95} \approx 0.30$ (UHF) and $0.33$ (L) for the fraction of clusters hosting at least one such transmitter, while on galaxy scales we derive $f_{\rm gal,95} \approx 0.16$ (UHF) and $0.22$ (L) for the fraction of member galaxies hosting at least one such transmitter (see
Table~\ref{tab:fractional_upper_limits}).

While these limits provide a benchmark for survey sensitivity, they remain subject to the geometric and duty-cycle constraints discussed in Section~\ref{subsub:transmitter_rate}.
These statistical claims are inherently dependent on the assumed transmitter duty cycle and beam solid angle; as such, they reflect the detectability of advanced civilizations rather than their absolute prevalence.

Our survey defines a unique extragalactic search space that is complementary to both high-sensitivity searches of individual nearby stars and targeted observations of single galaxies. By leveraging the immense stellar populations concentrated within galaxy clusters, we achieve a massive increase in the total number of systems surveyed.

A key outcome of this work is the demonstrated utility of multi-beam phased-array beamforming for RFI rejection. Spatial-frequency signal matching and cross-antenna validation efficiently eliminated both sky-propagating and local interference. 
These techniques, though conceptually straightforward, proved highly robust and can inform the development of automated RFI classifiers for future large-scale arrays, including the SKA.

Because our synthesized beams are much smaller than the targeted galaxy clusters (see $f_{\mathrm{cov}}$ in Tables~\ref{tab:galaxy_cluster_uhf} and~\ref{tab:galaxy_cluster_l}), they sample only a limited fraction of each cluster. Future surveys could broaden the beam---e.g., by down-weighting long baselines---to increase the surveyed stellar mass at a modest cost to point-source sensitivity. While our beamforming configuration was fixed by the BLUSE commensal pipeline, exploring this trade-off is a promising avenue for future work, provided that spatial RFI-rejection strategies (Section~\ref{sub:rfi-mitigation}) are not unduly compromised. 

Our survey opens a new window in the search for technosignatures. Galaxy clusters---containing hundreds of galaxies and up to $10^{13}$ stars---represent one of the richest environments for potential advanced civilizations. As wide-field, high-sensitivity facilities come online, the combination of large instantaneous star counts and powerful array-based RFI discrimination will enable increasingly stringent constraints on the prevalence of technologically capable life in the Universe.








\section*{Acknowledgments}
We thank the anonymous referee for their thorough review and constructive feedback, which have significantly improved the quality of our manuscript. 
YU thanks National Chung Hsing University (NCHU) for supporting research activities through the NCHU Scholarship and the NCHU Study Abroad Program. YU is also grateful to Breakthrough Listen for funding travel to South Africa and participation in the Third Annual Conference of the African Astronomical Society (AfAS-2023). YU would also like to extend thanks to Dr. Shotaro Yamasaki, Dr. Tomoki Wada, and Prof. Michael Garrett for providing valuable suggestions and advice, which significantly improved the content of this paper.  YU would like to express her gratitude to the Breakthrough Listen Initiative for supporting this work. 
TH acknowledges the support from the National Science and Technology Council (NSTC) of Taiwan through grants 113-2112-M-005-009-MY3, 113-2123-M-001-008, 111-2112-M-005-018-MY3, and the Ministry of Education of Taiwan through a grant 113RD109.
The MeerKAT telescope is operated by the South African Radio Astronomy Observatory, which is a facility of the National Research Foundation, an agency of the Department of Science and Innovation. 

This research uses services or data provided by the Astro Data Lab, which is part of the Community Science and Data Center (CSDC) Program of NSF NOIRLab. NOIRLab is operated by the Association of Universities for Research in Astronomy (AURA), Inc. under a cooperative agreement with the U.S. National Science Foundation.

As part of the Breakthrough Listen project, the BLUSE system on the MeerKAT telescope is sponsored by Breakthrough Initiatives, an organization affiliated with the Breakthrough Prize Foundation.
This project used public archival data from the Dark Energy Survey (DES). Funding for the DES Projects has been provided by the U.S. Department of Energy, the U.S. National Science Foundation, the Ministry of Science and Education of Spain, the Science and Technology Facilities Council of the United Kingdom, the Higher Education Funding Council for England, the National Center for Supercomputing Applications at the University of Illinois at Urbana-Champaign, the Kavli Institute of Cosmological Physics at the University of Chicago, the Center for Cosmology and Astro-Particle Physics at the Ohio State University, the Mitchell Institute for Fundamental Physics and Astronomy at Texas A\&M University, Financiadora de Estudos e Projetos, Funda{\c c}{\~a}o Carlos Chagas Filho de Amparo {\`a} Pesquisa do Estado do Rio de Janeiro, Conselho Nacional de Desenvolvimento Cient{\'i}fico e Tecnol{\'o}gico and the Minist{\'e}rio da Ci{\^e}ncia, Tecnologia e Inova{\c c}{\~a}o, the Deutsche Forschungsgemeinschaft, and the Collaborating Institutions in the Dark Energy Survey.
The Collaborating Institutions are Argonne National Laboratory, the University of California at Santa Cruz, the University of Cambridge, Centro de Investigaciones Energ{\'e}ticas, Medioambientales y Tecnol{\'o}gicas-Madrid, the University of Chicago, University College London, the DES-Brazil Consortium, the University of Edinburgh, the Eidgen{\"o}ssische Technische Hochschule (ETH) Z{\"u}rich,  Fermi National Accelerator Laboratory, the University of Illinois at Urbana-Champaign, the Institut de Ci{\`e}ncies de l'Espai (IEEC/CSIC), the Institut de F{\'i}sica d'Altes Energies, Lawrence Berkeley National Laboratory, the Ludwig-Maximilians Universit{\"a}t M{\"u}nchen and the associated Excellence Cluster Universe, the University of Michigan, the National Optical Astronomy Observatory, the University of Nottingham, The Ohio State University, the OzDES Membership Consortium, the University of Pennsylvania, the University of Portsmouth, SLAC National Accelerator Laboratory, Stanford University, the University of Sussex, and Texas A\&M University.
Based in part on observations at Cerro Tololo Inter-American Observatory, National Optical Astronomy Observatory, which is operated by the Association of Universities for Research in Astronomy (AURA) under a cooperative agreement with the National Science Foundation. 

%

\vspace{5mm}
\facilities{MeerKAT, Astro Data Lab}


\software{astropy \citep{2013A&A...558A..33A,2018AJ....156..123A}
          }



\clearpage

\appendix

\section{Example of Multi-Beam Frequency Inconsistency (CASE 1)}
\label{sec:appendix1}
\begin{figure*}[htbp]
    \centering
        \includegraphics[width=0.79\textheight]{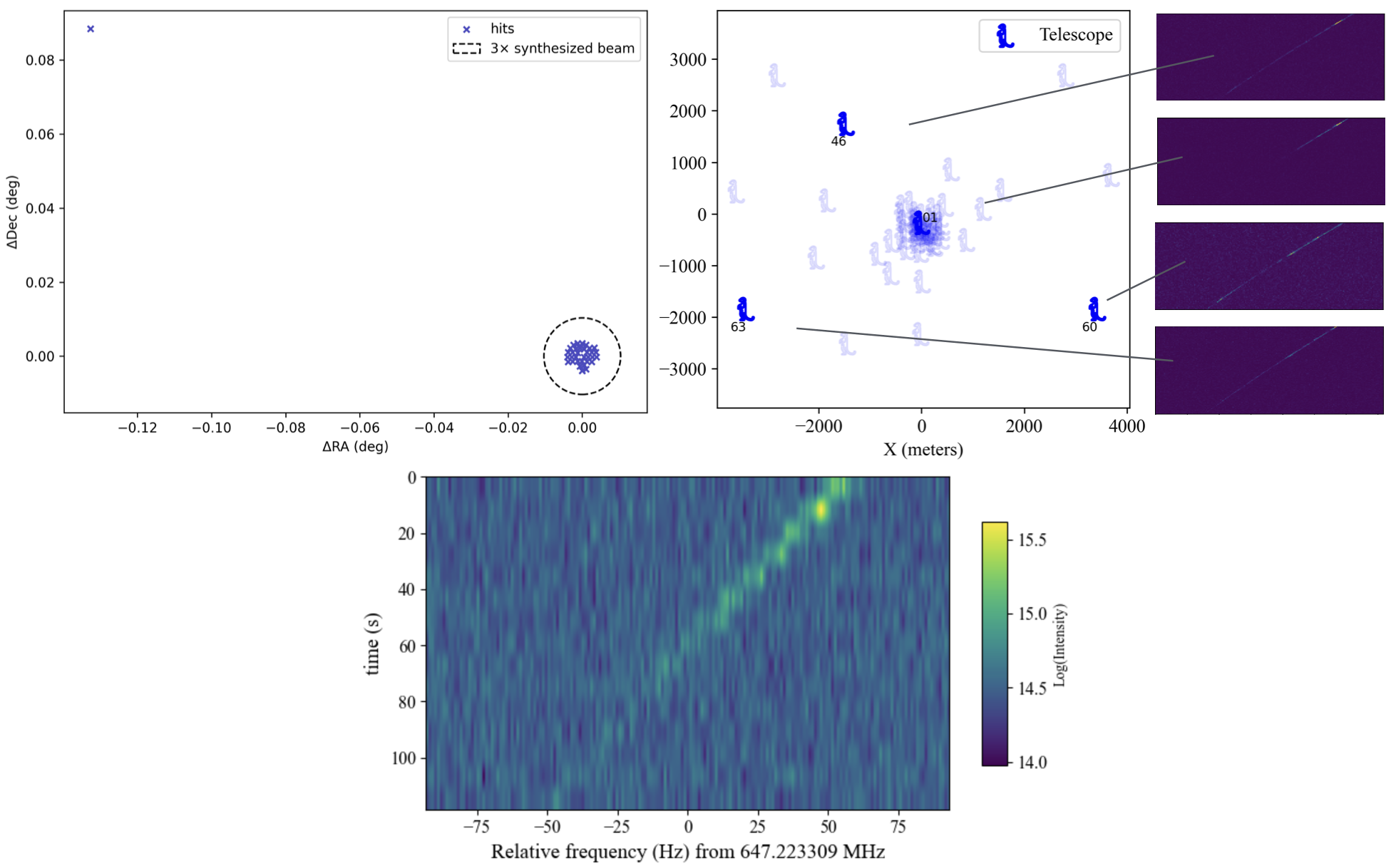}
    \caption{Schematic figure illustrating the multi-beam RFI-mitigation process for CASE~1.
\textit{Top left:} Relative sky positions of the hits sharing the same spectral feature,
with respect to the pointing center. Most lie within the beam containing the detection,
but one matching hit (upper left) falls well outside three times the synthesized beam
FWHM ($3\,\theta_{\mathrm{syn}}$, dashed circle; note that the full primary field of view
is much larger) and is offset in frequency by more than our 1\,Hz matching tolerance.
This spatial and spectral mismatch alone is sufficient to classify the event as RFI; the
per-antenna consistency check of CASE~2 is not required here. \textit{Top middle:}
Antenna positions, with the antennas shown at right highlighted. \textit{Right:} Dynamic
spectra for those individual antennas. \textit{Bottom:} Dynamic spectrum of the hit,
showing a drifting narrowband feature near 647.223\,MHz.}
    \label{fig:appendix_case1}
\end{figure*}

\section{Example of Full-Array Inconsistency (CASE 2)}
\label{sec:appendix2}
\begin{figure*}[htpb]
    \centering
    \includegraphics[width=0.8\textheight]{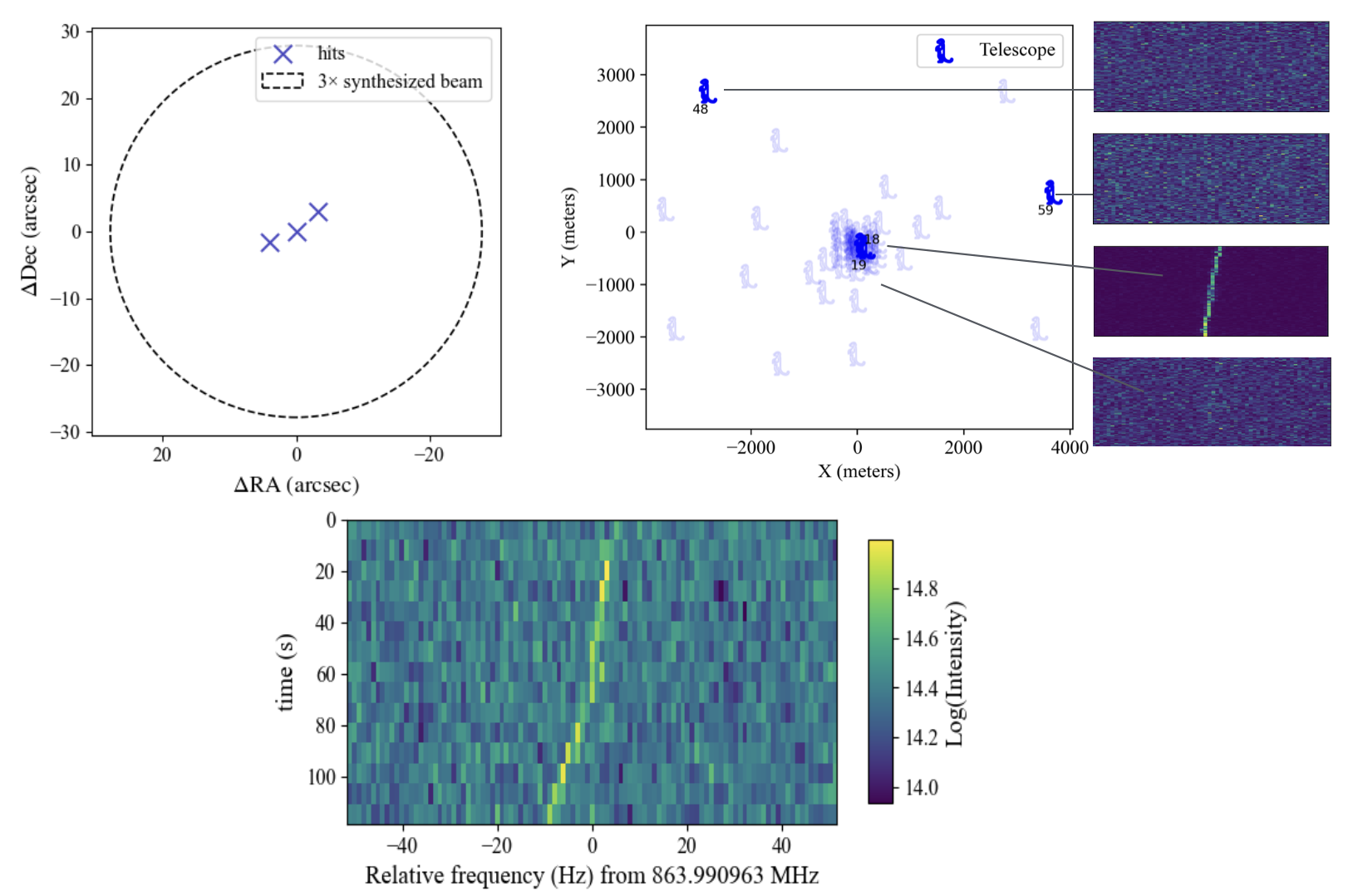}
    \caption{Same as Fig.~\ref{fig:appendix_case1}, but for CASE~2, in which the signal
    appears within the nominal beam but is detected only by a subset of antennas. The
    dynamic spectrum shows a narrow drifting feature; this event is classified as RFI because of its inconsistent appearance across antennas.}
    \label{fig:appendix_case2}
\end{figure*}
\clearpage



\bibliography{bib}{}
\bibliographystyle{aasjournal}



\end{document}